\documentclass{aastex701}

\shorttitle{Detecting Clouds with Night-Sky-Brightness Photometers}
\shortauthors{Falco}

\usepackage{xcolor}

\begin{document}

\title{Detecting Clouds with Night-Sky-Brightness Photometers: Performance and Pitfalls}
\correspondingauthor{Emilio E. Falco}
\author[0000-0002-7061-6519]{Emilio E. Falco}
\affiliation{Southern Arizona Chapter, DarkSky International,
  Tucson, AZ 85721, USA}
\email{chair@darkskysoaz.org}

\begin{abstract}
Ground-based night-sky-brightness photometers are widely used to
monitor light pollution, and the same time series can be used to flag
cloud cover. We evaluate a sliding-window $\chi^2$ statistic, the
summed squared residuals of the readings in a moving window about a
locally linear fit, used by the Dark Sky Network in the
southwestern United States, against an independent reference: the NOAA
GOES-18 ABI-L2-ACM clear-sky mask, matched reading by reading at five
site/instrument combinations. At the established threshold
$\chi^2=0.009$, Sky Quality Meter $\chi^2$ agrees with GOES-18
for 86--88\% of readings at sites with substantial artificial skyglow
(sensitivity 0.86--0.93), but misses 45\% and 62\% of satellite-cloudy
readings at the two darkest sites, and a
receiver-operating-characteristic analysis shows that a lower
threshold would not close the gap. GOES-18 cloud-top retrievals show
that 81--96\% of the misses at each of three sites are high (median
top 8.7--9.8~km), ice-phase cloud, mostly optically thin (median
optical depth 0.3--0.9) cirrus; a single persistent cirrus deck can go
unregistered for an entire night. Readings flagged cloudy under
clear sky cluster near local midnight, and so do the nightly $\chi^2$
maxima at all eight stations examined. A within-night shuffle test
shows that this clustering is produced by the $\chi^2$ pipeline
itself: near the ends of each night $\chi^2$ the sliding-window is adjusted
to use quadratic fits to only 4--9 readings and is systematically small, so
the nightly maximum falls in the middle of the night. Shuffled data,
and pure noise, cluster at least as strongly as the real records. With
a uniform linear window restricted to astronomical night the midnight
excess disappears, and a real signal emerges instead: on clear nights
at the two urban sites $\chi^2$ peaks at a median 22:40--22:56 local
time, consistent with the evening decline of artificial lighting. A
second artifact accompanies moonrise and moonset: at two dark sites,
27 of 29 horizon crossings of the Moon under clear skies raise
$\chi^2$ above the threshold, by up to 0.16~mag$^2$, and fitting a
cubic instead of a line within $\pm1.75$~h of each crossing removes
most of the effect. Pairing $\chi^2$ with satellite cloud
data at dark sites and validating any temporal pattern in such
statistics is required before interpreting it climatologically.
\end{abstract}


\section{Introduction} \label{sec:intro}

Automated cloud detection is a standard requirement for any
continuously operating night-sky-brightness (NSB) monitoring network:
cloud\footnote{We use ``cloud'' as a mass noun for the presence of
clouds in the photometer's field of view, regardless of their type or
amount.} strongly and rapidly modulates measured NSB and must be
flagged before the data are used for trend analysis, light-pollution
modeling, or public reporting. Dedicated ground-based cloud sensors,
such as all-sky transmission monitors \citep{aceituno2011}, all-sky
cameras using star-visibility astrometry \citep{mandat2014}, and
infrared sky-temperature sensors, are effective but add cost and
complexity, so a natural question is how well the NSB photometers
themselves can detect cloud. \citet{cavazzani2020} developed an algorithm
for night cloud detection from Sky Quality Meter (SQM) time series at La
Silla and Asiago (3- and 5-minute cadence) and reported agreement of
97.2\% and 94.6\%, respectively, with nighttime cloud cover from the GOES
and Aqua satellites; \citet{cavazzani2025} have since presented an
algorithm that uses the SQM as both a night cloud detector and an
aerosol-concentration meter. \citet{massetti2023} combined an SQM with an
infrared sky-temperature sensor and found the two measurements
complementary, with NSB performing better on moonless nights and sky
temperature on moonlit ones.

The Dark Sky Network (DSN), described in a companion instrument paper
\citep[hereafter Paper~I;][]{paper1}, flags cloud with a
sliding-window $\chi^2$ statistic introduced by \citet{grauer2019},
with an empirically determined clear/cloudy threshold of
$\chi^2=0.009$ for SQM sensors that was validated by
\citet{grauer2021}; a similar detection threshold has been suggested
by \citet{cavazzani2020,cavazzani2025}. Within each moving window of
consecutive brightness readings, a local linear (sloped) fit is taken
as the reference, and $\chi^2$ is the sum of the squared residuals of
the readings about that fit (in mag$^2$; Appendix~\ref{app:mc}). The
reference is deliberately low-order: a steady, locally linear
brightness change, whether from a cloud smoothly thickening or
thinning, or from any other gradual process, is substantially absorbed
by the fit.
Therefore, the statistic responds to brightness changes on timescales
shorter than the window, which clouds produce, and is insensitive to
the slow, smooth variation of the sky above them.
That design choice has two costs. Sufficiently
smooth, gradual cloud evolution can escape detection, and $\chi^2$
cannot distinguish a departure from local linearity caused by cloud
from one caused by a comparably non-linear non-cloud brightness
trend. Such non-cloud trends are not hypothetical: multi-site TESS-W
and SQM campaigns have documented that natural NSB is
rarely constant even under clear, moonless conditions at pristine
sites, varying on timescales from minutes to months in ways tied to
solar and space-weather activity rather than to cloud
\citep{grauer2021, alarcon2021}.

This paper examines both costs. In Section~\ref{sec:validation} we
evaluate $\chi^2$ as a cloud detector against an independent satellite
reference, the GOES-18 ABI-L2-ACM clear-sky mask, matched reading by
reading at six site/instrument combinations spanning urban to very
dark sites; characterize the disagreements physically with GOES-18
cloud-top phase, optical depth, and height retrievals; examine
individual nights; compare co-located SQM and TESS-W sensors; and
simulate the response of $\chi^2$ to a cloud event. One result of that
analysis, that readings flagged cloudy under a clear sky cluster near
local midnight, echoes an unexpected feature of the example nights in
Paper~I, in which $\chi^2$ rose consistently in the middle of the night
regardless of lunar phase. Section~\ref{sec:establishing} shows that the
nightly $\chi^2$ maxima cluster near midnight at all eight stations
examined, uses a within-night shuffle test to show that the clustering is
produced by the pipeline's treatment of the beginning and end of each
night, and identifies the genuine time-of-night signal that remains once
that effect is removed.
Section~\ref{sec:lunarartifact} documents a second, lunar artifact at
moonrise and moonset and tests a remedy.
Section~\ref{sec:discussion} discusses the implications for cloud
screening, and Section~\ref{sec:conclusions} summarizes. Acknowledgements are
in Section ~\ref{sec:acknowledgements}. 

\section{Data and Instrumentation} \label{sec:data}

The DSN instrumentation, site network, and the implementation of the
$\chi^2$ statistic are described in Paper~I; we summarize only what is
needed here. One point bears restating explicitly, since it is central
to both parts of this paper: $\chi^2$'s reference within each sliding
window is a low-order polynomial: a linear (degree-1, i.e.\ sloped)
fit in the interior of each night, and a quadratic fit to a shorter,
one-sided window near the beginning and end of the night
(Appendix~\ref{app:mc}). $\chi^2$ is an un-normalized sum of squared
residuals, so its values are in mag$^2$, and because the number of
readings and the fit order differ between these regimes, values near
the ends of a night are systematically smaller than in its interior
for the same sky; Section~\ref{sec:establishing} shows the
consequence.  This is a deliberate but consequential design choice. A
low reference order keeps the statistic sensitive to short-timescale
irregularity without being triggered by every gradual brightness
change; the trade-off is that a sufficiently smooth, near-linear trend
over the window -- whether from a uniformly thickening cloud layer or
any other gradual process -- is substantially absorbed by the fit and
contributes little to $\chi^2$. This is an acknowledged limitation of
the system, not merely a hypothetical one: it means genuinely cloudy
nights with smooth, gradual cloud evolution can be
under-detected. Raising the reference to a higher order would not
resolve this for free, since it would only widen the class of
brightness changes, cloud-driven or not, that the statistic
absorbs rather than flags; the reference order is a
sensitivity/specificity trade-off, not a free parameter to be tuned
away.

\subsection{Stations} \label{sec:stations}

Table~\ref{tab:stations} lists the stations used. They span the range of
DSN site types, from urban to the darkest remote reference site (site
categories from Paper~I).

\begin{table}[htbp]
\centering
\caption{DSN stations used in this paper. \label{tab:stations}}
\footnotesize
\setlength{\tabcolsep}{4pt}
\begin{tabular}{llll l}
\hline\hline
Station & DSN ID & Sensor & Setting & Sections \\
\hline
Catalina, AZ & DSN031-S & SQM & Urban & \ref{sec:validation}, \ref{sec:establishing} \\
Tubac, AZ & DSN014-S & SQM & Dark semi-rural & \ref{sec:validation}, \ref{sec:establishing} \\
 & DSN014-T & TESS-W & & \ref{sec:valsites}, \ref{sec:mc} \\
Cosmic Campground, NM & DSN035-S & SQM & Dark Sky Sanctuary & \ref{sec:validation}, \ref{sec:establishing} \\
Sugarloaf Mtn., AZ$^a$ & DSN003-S & SQM & Darkest (reference) & \ref{sec:validation}, \ref{sec:establishing} \\
Tucson, AZ$^b$ & DSN029-T & TESS-W & Bright urban & \ref{sec:establishing} \\
Winer Obs., Sonoita, AZ & DSN024-S & SQM & Dark rural & \ref{sec:establishing}, \ref{sec:lunarartifact} \\
Santa Rita Exp. Range, AZ & DSN039-S & SQM & Dark rural & \ref{sec:establishing}, \ref{sec:lunarartifact} \\
\hline
\multicolumn{5}{l}{$^a$ Chiricahua National Park. \quad $^b$ Urban fringe.} \\
\end{tabular}
\end{table}

\subsection{Processing and Records} \label{sec:records}

All $\chi^2$ values in this paper were computed with version~V04 of the
DSN processing pipeline (Paper~I), which uses a window of $N=19$ readings
for 5-minute cadence and $N=9$ for 10-minute cadence; records at faster
cadence (1~minute at Catalina in 2024--2025) are first thinned to
5~minutes. Section~\ref{sec:establishing} uses the complete V04 record of
the seven SQM and TESS-W records in Table~\ref{tab:stations} with more than a few
weeks of data: Sugarloaf (DSN003-S, 10-minute cadence, 2017 March to 2026
October, 3{,}402 nights), Tucson (DSN029-T, 5-minute, 2021--2025, 1{,}752
nights), Cosmic Campground (DSN035-S, 2018--2026, 2{,}410 nights),
Catalina (DSN031-S, 2023--2026, 1{,}126 nights), Tubac (DSN014-S, 2025--2026,
557 nights), Winer (DSN024-S, 2025--2026,
315 nights), and the Santa Rita Experimental Range (DSN039-S, 2026, 183
nights). A ``night'' is a contiguous run of readings with the Sun below
$-3^\circ$, as in the pipeline; the time of each night's $\chi^2$ maximum
(``peak time'') is taken over readings with the Sun below $-18^\circ$, in
local standard time (MST; Arizona does not observe daylight saving time,
and the New Mexico station is also analyzed in MST). A night is ``clear''
if its maximum $\chi^2$ over those readings is below 0.009.

\subsection{Ancillary Data} \label{sec:ancillary}

The ancillary data come from NOAA's GOES-18 satellite, whose
ABI-L2-ACM (``Clear Sky Mask'') cloud product is a four-level
per-pixel cloud classification (clear / probably clear / probably
cloudy / cloudy) derived from infrared brightness-temperature tests at
$\sim$2~km resolution and 5-minute cadence
\citep{goes18acm}. Section~\ref{sec:validation} matches randomly
sampled readings to ACM (Section~\ref{sec:valmethod}); for the
disagreement cases it also uses the GOES-18 cloud-top phase
(ABI-L2-ACTP), cloud optical depth (ABI-L2-COD), and cloud-top height
(ABI-L2-ACHA) products and Channel~13 (10.3~$\mu$m) imagery
\citep{goes18cloud}, and Channel~13 and Channel~15 (12.3~$\mu$m)
brightness temperatures for the split-window test of
Section~\ref{sec:discdetect}.

\section{Cloud Detection Performance Against an Independent Satellite Reference} \label{sec:validation}

We first ask the basic operational question: how well does $\chi^2$, at
its established 0.009 threshold, agree with an independent cloud
reference; where does it fail; and how does it respond to a cloud
event?  Section~\ref{sec:valmethod} describes the matching;
Sections~\ref{sec:valsites} and \ref{sec:cirrus} present the agreement
and the physical nature of the misses; Section~\ref{sec:casestudy}
examines three individual nights; Section~\ref{sec:fp} the opposite
failure; and Section~\ref{sec:mc} a Monte Carlo simulation of a cloud
event.

\subsection{Method} \label{sec:valmethod}

For each site we drew a random sample of readings taken under Paper~I's
standard nightly conditions (SNC: Sun below $-18^\circ$ and Moon below
$-10^\circ$) and matched each to the nearest GOES-18 ABI-L2-ACM scan
(Section~\ref{sec:data}) within 3~minutes, at the ACM pixel nearest the
site's coordinates. ACM categories 2--3 (probably cloudy, cloudy) were
treated as the ``cloudy'' reference against which the $\chi^2=0.009$
threshold was evaluated. We report sensitivity (the fraction of
ACM-cloudy readings with $\chi^2\ge0.009$), specificity (the fraction of
ACM-clear readings with $\chi^2<0.009$), positive predictive value
(PPV), and overall agreement.

Two clarifications about ACM itself must be stated. ``Probably
clear'' and ``probably cloudy'' are confidence tiers from NOAA's
multispectral threshold tests, not literal probabilities; treating
category 2 as cloudy is a boundary we impose, not one ACM reports
numerically. And ACM is calibrated against an active sensor: its
cloud-detection thresholds were derived from collocated CALIPSO/CALIOP
lidar cloud detections \citep{heidinger2011}, and NOAA's validation of
the same ABI cloud-mask algorithm on GOES-16 found its accuracy
specifications met against CALIOP, with about 87\% correct cloud
detection globally by day and by night, while noting that warm low
stratus can be missed at night \citep{noaa2018}. We have not
independently re-validated ACM for GOES-18 at our sites, however: our
comparison tests whether $\chi^2$ agrees with ACM, a statement about
agreement between two methods rather than an absolute accuracy for
either. One further caveat applies throughout: ACM relies on infrared
tests after dark and can miss low, thin cloud.

\subsection{Agreement Across Sites} \label{sec:valsites}

\begin{figure*}[htbp]
\centering
\includegraphics[width=\textwidth]{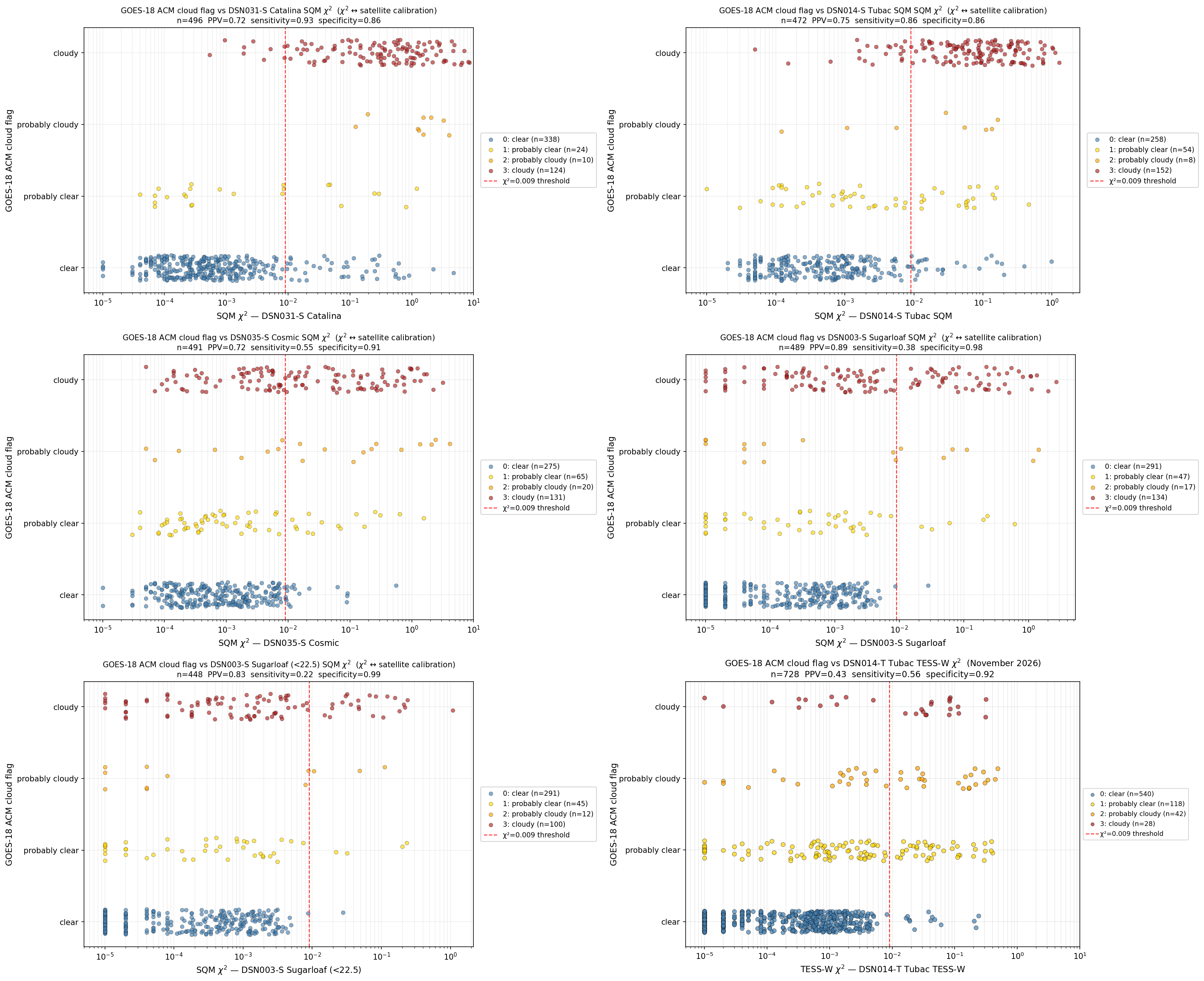}
\caption{Agreement of $\chi^2$ with the GOES-18 ACM cloud flag for six
  site/instrument combinations. Each point is a randomly sampled
  reading under standard nightly conditions matched to the nearest ACM
  scan within 3~minutes; points are jittered vertically within their
  ACM category. The red dashed line marks the established
  $\chi^2=0.009$ threshold. At Catalina and Tubac the cloudy points
  fall almost entirely to the right of the threshold; at Cosmic and
  Sugarloaf they spread across the full $\chi^2$ range. The TESS-W
  panel (DSN014-T, Tubac) shows all SNC readings of November 2026 rather
  than a random sample.
  The fifth panel
  excludes Sugarloaf readings fainter than 22.5 mag arcsec$^{-2}$.}
\label{fig:Q}
\end{figure*}

Table~\ref{tab:agreement} and Figure~\ref{fig:Q} summarize the
comparison for six site/instrument combinations. At Catalina (DSN031-S)
and Tubac (DSN014-S), $\chi^2$ at the 0.009 threshold agrees with ACM for
88\% and 86\% of readings, with sensitivity 0.93 and 0.86 and
specificity 0.86 and 0.86: the threshold performs well against an
independent, site-agnostic reference. At the two darkest sites,
specificity remains high (0.91 at Cosmic, 0.98 at Sugarloaf) but
sensitivity falls to 0.55 and 0.38: more than half of Sugarloaf's
ACM-cloudy readings have $\chi^2$ below threshold. The sensitivity
ordering, from urban Catalina (0.93) through semi-rural Tubac (0.86) and
dark Cosmic (0.55) to the darkest site, Sugarloaf (0.38), tracks site
darkness.

The co-located TESS-W at Tubac (DSN014-T) has a single month of usable
record so far\footnote{DSN014-T is fitted with a datalogger board
(TESS-WDL). Until October 2026 its firmware (v4.32) waited at most
10~s for photodiode pulses in datalogger mode, which truncated
measurements under skies fainter than about 20~mag~arcsec$^{-2}$ and
made the readings noisy and biased. Firmware v4.331, installed in
October 2026, corrects this (TESS developer, priv.\ comm.); earlier
DSN014-T readings are not used here. The Tucson TESS-W (DSN029-T),
which has no datalogger board, is not affected.}: all 728 SNC readings
of November 2026 (24 nights, 70 ACM-cloudy). At the 0.009 threshold
its sensitivity is 0.56 and its specificity 0.92 (AUC 0.81). For all
423 of these readings that have a DSN014-S counterpart, the SQM gives
sensitivity 0.74 and specificity 0.81 against the TESS-W's 0.39 and
0.93. TESS-W $\chi^2$ runs well below the SQM's
(Section~\ref{sec:mc}), so the SQM threshold is too high for it: 90\%
specificity is reached at 0.0046, with sensitivity 0.60. A definitive
TESS-W threshold will be set from a longer record as the DSN
accumulates data.

\begin{deluxetable}{lrrrrrrrrrrl}
\tabletypesize{\scriptsize}

\tablecaption{Agreement of $\chi^2$ ($\ge0.009$ = cloudy) with GOES-18
  ACM ($\ge2$ = cloudy). TP, FP, FN, TN are counts of true positives,
  false positives, false negatives, and true negatives. AUC is the
  area under the ROC (Receiver Operating Characteristic) curve
  \citep{fawcett2006} for $\chi^2$ as a predictor of ACM$\ge$2. The
  last column, Sens.$_{90}$, gives the sensitivity at the smallest
  $\chi^2$ threshold that achieves $\ge$90\% specificity (that
  threshold in parentheses).
  \label{tab:agreement}}

\tablehead{\colhead{Site (instrument)} & \colhead{$n$} & \colhead{TP}
  & \colhead{FP} & \colhead{FN} & \colhead{TN} & \colhead{Sens.} &
  \colhead{Spec.} & \colhead{PPV} & \colhead{Agree.} & \colhead{AUC} &
  \colhead{Sens.$_{90}$ (thr.)}}  \startdata Catalina (DSN031-S, SQM)
& 496 & 125 & 49 & 9 & 313 & 0.93 & 0.86 & 0.72 & 0.88 & 0.95 & 0.84
(0.0343) \\ Tubac (DSN014-S, SQM) & 472 & 137 & 45 & 23 & 267 & 0.86 &
0.86 & 0.75 & 0.86 & 0.92 & 0.81 (0.0145) \\ Cosmic (DSN035-S, SQM) &
491 & 83 & 32 & 68 & 308 & 0.55 & 0.91 & 0.72 & 0.80 & 0.80 & 0.58
(0.0075) \\ Sugarloaf (DSN003-S, SQM), all readings & 489 & 57 & 7 &
94 & 331 & 0.38 & 0.98 & 0.89 & 0.79 & 0.75 & 0.52 (0.0025)
\\ Sugarloaf (DSN003-S, SQM), mag $<22.5$ & 448 & 25 & 5 & 87 & 331 &
0.22 & 0.99 & 0.83 & 0.79 & 0.69 & 0.40 (0.0025)
\\ Tubac (DSN014-T, TESS-W), Nov.\ 2026 & 728 & 39 & 52 & 31 & 606 &
0.56 & 0.92 & 0.43 & 0.89 & 0.81 & 0.60 (0.0046)
\\ \enddata
\end{deluxetable}

Sugarloaf needs one qualification. Paper~I shows that SQM readings
fainter than 22.5 mag arcsec$^{-2}$ at Sugarloaf are unreliable, most
likely because of condensation on the sensor. Of the 57 ACM-cloudy
readings that $\chi^2$ does flag at Sugarloaf, 32 (56\%) are fainter
than 22.5, whereas only 7 of the 94 it misses are. Excluding those
readings lowers the sensitivity from 0.38 to 0.22
(Table~\ref{tab:agreement}, Figure~\ref{fig:Q}), so part of Sugarloaf's
apparent agreement with ACM comes from readings whose reliability is in
doubt. One cannot, however, separate condensation from genuine
cloud-driven darkening with these data: at an isolated dark site, thick
cloud can also darken the sky by blocking natural sky light
(Appendix~\ref{app:mc}), so excluding faint readings may remove some real
cloudy-sky readings as well. We therefore show both versions and regard
0.22--0.38 as the plausible range for Sugarloaf.

Is the threshold simply wrong for the dark sites? The last two
columns of Table~\ref{tab:agreement} say largely not. The area under the
ROC curve (AUC, with ACM$\ge$2 as the positive class) is 0.96 at
Catalina and 0.92 at Tubac but 0.80 at Cosmic and 0.75 at Sugarloaf.
The threshold that yields 90\% specificity is close to the operational
0.009 at Cosmic (0.0075); at Sugarloaf it is lower (0.0025) but buys
little, since even then the sensitivity reaches only 0.52, and a
threshold of 0.004 raises it from 0.38 to only 0.46 while specificity
falls from 0.98 to 0.96. At Catalina, where the 0.009 threshold already
detects 93\% of ACM-cloudy readings, the 90\%-specificity threshold is
higher (0.034). The dark-site shortfall
reflects substantial overlap between the $\chi^2$ distributions of
cloudy and clear readings, not a miscalibrated threshold.

\subsection{Most Misses Are Thin, High Cirrus} \label{sec:cirrus}

To characterize the misses physically, for every reading where ACM
classified the sky as cloudy while $\chi^2$ stayed below 0.009 (``ACM
cloudy / $\chi^2$ clear''; $n=23$ at Tubac, 68 at Cosmic, and 94 at
Sugarloaf, the complete set of such cases in each sample) we retrieved
the co-located GOES-18 cloud-top phase (ABI-L2-ACTP), cloud optical
depth (ABI-L2-COD), and cloud-top height (ABI-L2-ACHA) products
\citep{goes18cloud}. Catalina's 9 misses were not examined. The Tubac
cases are listed in full in Table~\ref{tab:tubac}
(Appendix~\ref{app:tubac}).

\begin{table}[htbp]
\centering
\caption{GOES-18 cloud properties of ``ACM cloudy / $\chi^2$ clear''
  readings. Median height and optical depth $\tau$ are for the
  ice-phase cases (a few heights were not retrieved). Non-ice cases
  are liquid, supercooled-liquid, or mixed phase; their mean height is
  given. \label{tab:cirrus}} \small
\begin{tabular}{lrrccrr}
\hline\hline
Site & Misses & Ice phase & Median & Median & Ice with & Non-ice \\
 & & & height (km) & $\tau$ & $\tau<1$ & (mean km) \\
\hline
Tubac (DSN014-S) & 23 & 22 (96\%) & 9.8 & 0.60 & 55\% & 1 (3.5) \\
Cosmic (DSN035-S) & 68 & 58 (85\%) & 9.0 & 0.33 & 84\% & 10 (4.0) \\
Sugarloaf (DSN003-S) & 94 & 76 (81\%) & 8.7 & 0.94 & 57\% & 18 (4.3) \\
\hline
\end{tabular}
\end{table}

\begin{figure*}[htbp]
\centering
\includegraphics[width=0.92\textwidth]{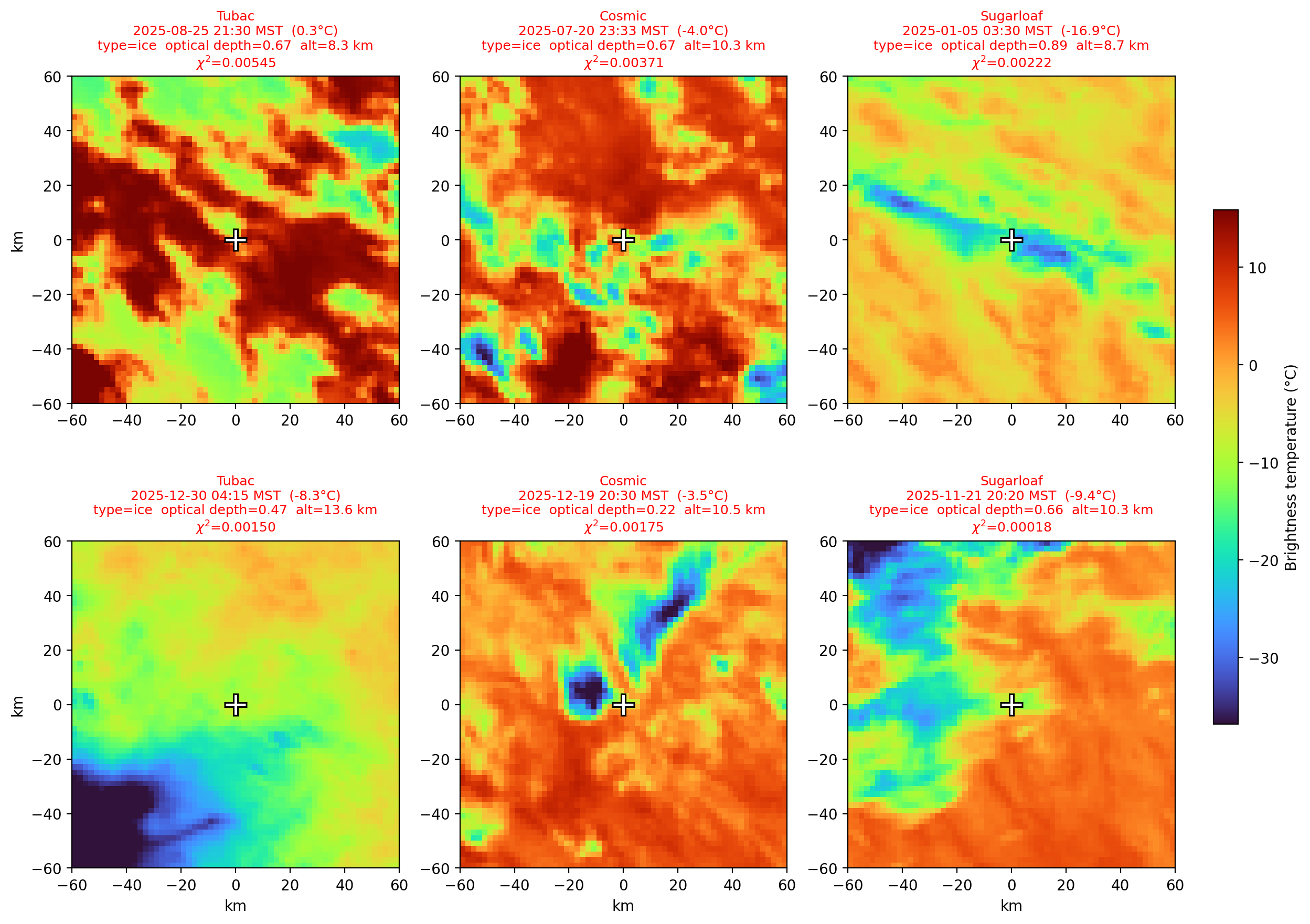}
\caption{GOES-18 IR (Channel 13) over Tubac, Cosmic, and Sugarloaf
  (columns) for two ``ACM cloudy / $\chi^2$ clear'' cases each (rows),
  chosen as illustrative thin, high cases (optical depth $<1$, height
  $>8$~km) from the full sets of misses; same color scale in all
  panels. Streaky, wave-like cirrus textures are visible in several
  panels, yet none of these readings approaches the 0.009 threshold.}
\label{fig:R}
\end{figure*}

Table~\ref{tab:cirrus} and Figure~\ref{fig:R} show a remarkably
consistent picture. Between 81\% and 96\% of the misses at each site are
ice-phase cloud, with median cloud-top heights of 8.7--9.8~km and median
optical depths of 0.33--0.94 (55--84\% of the ice-phase cases have
optical depth below 1). The remaining misses are lower, liquid- or
mixed-phase cloud at 3--4~km. These are overwhelmingly high, optically
thin cirrus: a genuine atmospheric feature that GOES-18 detects readily,
because a cold, thin ice layer stands out clearly against a warm surface
in thermal infrared, but that a ground-based photometer cannot register
reliably, because such cloud barely attenuates starlight.

Two properties of $\chi^2$ compound this. First, the statistic responds
only to departures from a locally linear brightness trend
(Section~\ref{sec:data}): a cirrus layer that thickens or thins smoothly,
as in Section~\ref{sec:casestudy}, is largely absorbed by the linear
reference. Second, at a dark site a ground photometer sees thin cirrus
mainly through light that the cloud scatters back down, and there is
little artificial light there to scatter; the sensitivity ordering of
Table~\ref{tab:agreement} is what that expectation predicts, although we
have not tested it directly. The fraction of ACM-cloudy readings that
$\chi^2$ misses ($1-$sensitivity) is 7\% at Catalina, 14\% at Tubac,
45\% at Cosmic, and 62\% at Sugarloaf.

These reading-level misses carry over to whole nights. For the
Sugarloaf nights used in Paper~I's test of whether clouds over Tucson
brighten the zenith at Sugarloaf (Paper~I, Section~7.5.2), we sampled
ACM at the Sugarloaf pixel once an hour through astronomical night (Sun
below $-18^\circ$), kept only good-quality scans (DQF $=0$), and called
a night ACM-cloudy if at least half of its scans, and at least three,
had ACM~$\ge2$. Of the 478 nights between 2023 January 4 and 2025
June 30 that pass Paper~I's clear-night selection (every SNC reading
with $\chi^2<0.009$) and have an ACM classification, 73 (15\%) are
ACM-cloudy. The fraction is strongly seasonal: 33\% (30 of 91 nights)
in June--August, 16\% (21/130) in December--February, 11\% (17/154) in
March--May, and 5\% (5/103) in September--November. The summer peak
falls in the North American monsoon, when high cloud is most frequent
over southern Arizona. A $\chi^2$-only selection of clear nights at a
dark site therefore retains about one partly cloudy night in seven, and
more in summer, one in three. Because cloud at Sugarloaf is correlated with
regional weather, this contamination is not random: in Paper~I, ACM
shows cloud at Sugarloaf on 42\% (28/66) of these nights when Tucson
was overcast, against 11\% (45/412) when Tucson was clear, enough to
produce a small spurious dimming of the Sugarloaf zenith on
Tucson-overcast nights. The night-level fraction is subject to the
same caveats as the reading-level comparison: ACM can miss low cloud
at night, and we have not independently validated it at our sites.

\subsection{Three Contrasting Nights} \label{sec:casestudy}

\begin{figure}[htbp]
\centering
\includegraphics[width=0.8\textwidth]{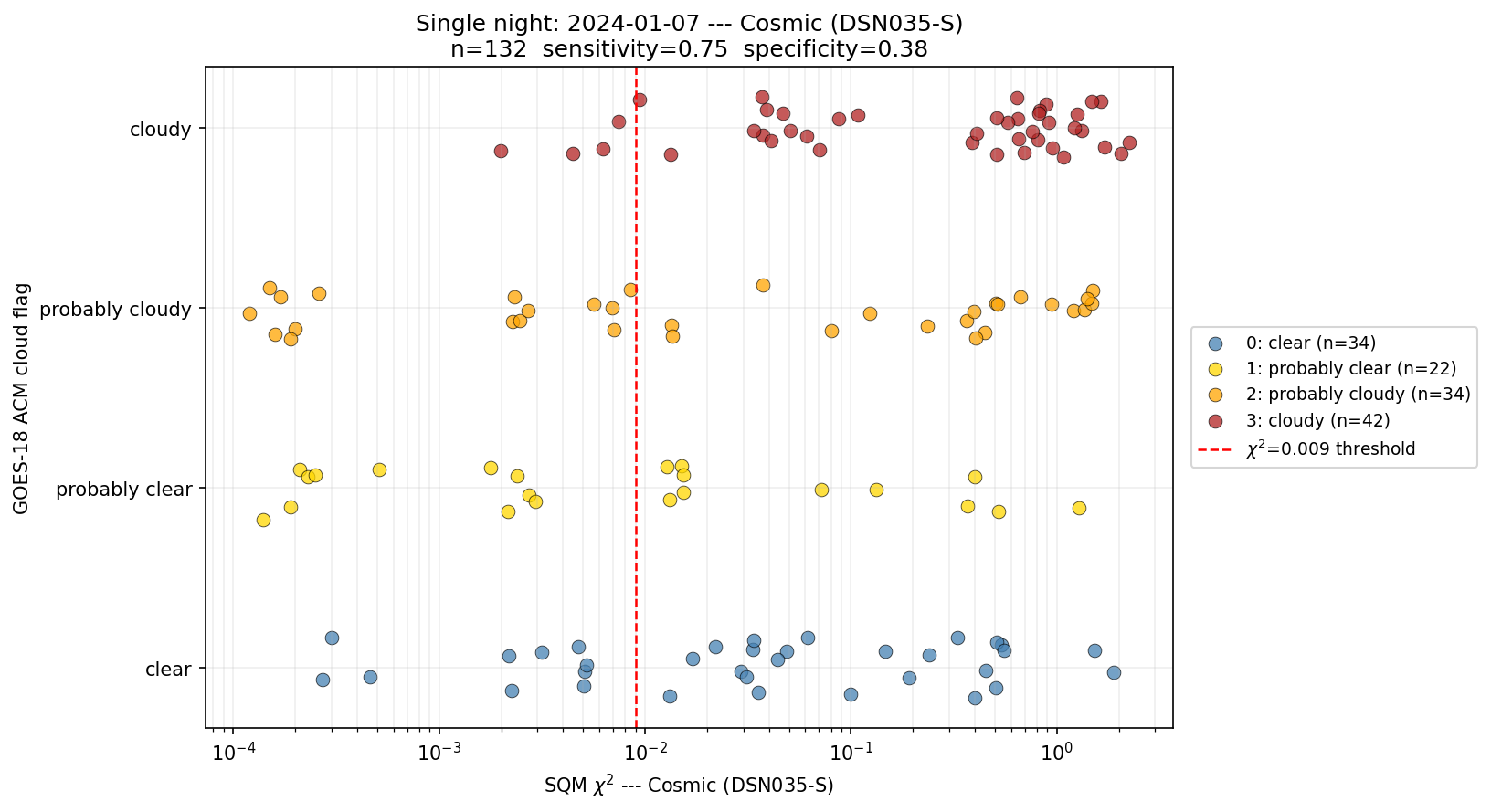}
\includegraphics[width=0.8\textwidth]{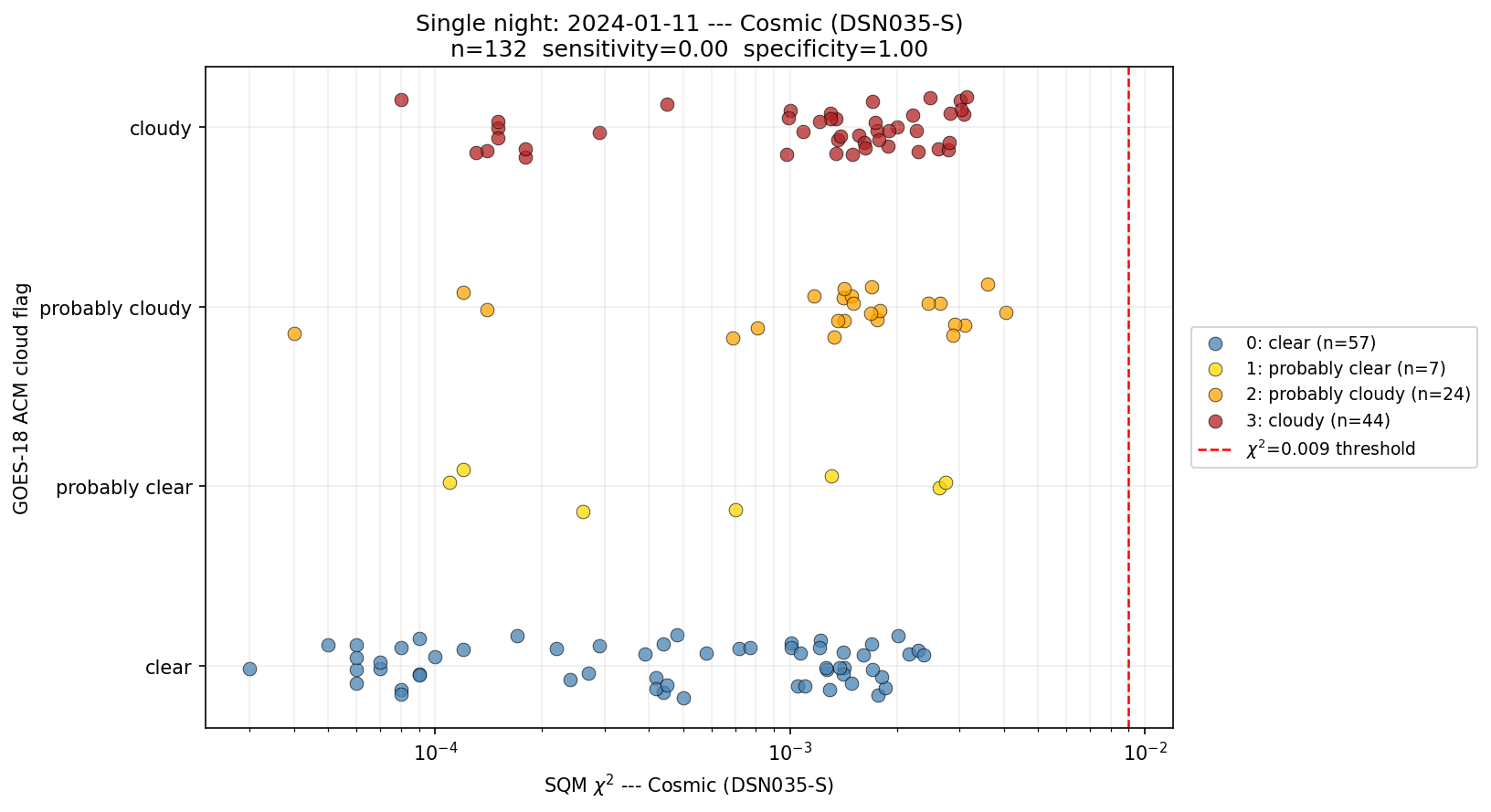}
\includegraphics[width=0.8\textwidth]{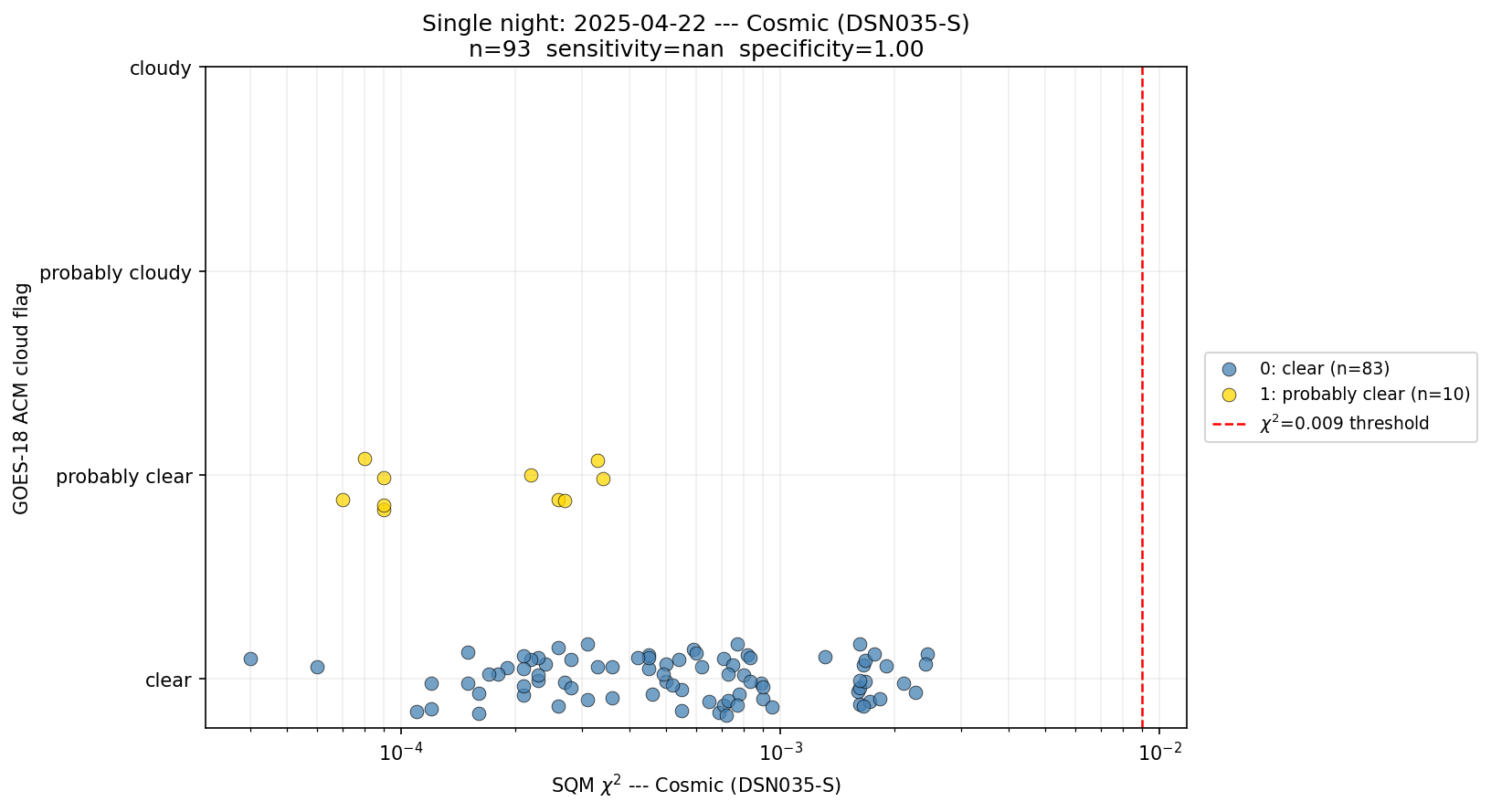}
\caption{Every $\chi^2$ reading matched to its nearest ACM scan for three
  individual nights at Cosmic. Top: 2024-01-07 ($n=132$), an active,
  rapidly-changing-weather night. Middle: 2024-01-11 ($n=132$),
  dominated by a single persistent cirrus deck (Figure~\ref{fig:M}).
  Bottom: 2025-04-22 ($n=93$), a clear night (Figure~\ref{fig:O});
  sensitivity is undefined because no scan is classified cloudy.}
\label{fig:KL}
\end{figure}

The statistics above pool together the readings from hundreds of
nights. Three individual nights at Cosmic (DSN035-S), each matched
against every ACM scan of the night rather than a sparse sample, show
what they mean in practice (Figure~\ref{fig:KL}).

The first two nights sit at opposite extremes of the same underlying
mechanism. On 2024-01-07, $\chi^2$ is elevated through much of the
night regardless of ACM's call (sensitivity 0.75, specificity 0.38,
$\chi^2$ reaching 2.2), consistent with frequent discrete,
punctuated weather transitions repeatedly violating local linearity,
exactly the regime $\chi^2$ is designed to catch. On 2024-01-11,
$\chi^2$ never once exceeds 0.009 the entire night (sensitivity 0.00,
specificity 1.00) despite ACM classifying 44 of 132 scans cloudy and a
further 24 probably cloudy -- $\chi^2$'s maximum across every ACM
category that whole night is 0.0041, more than 500 times
below 2024-01-07's maximum.

\begin{figure}[htbp]
\centering
\includegraphics[width=\textwidth]{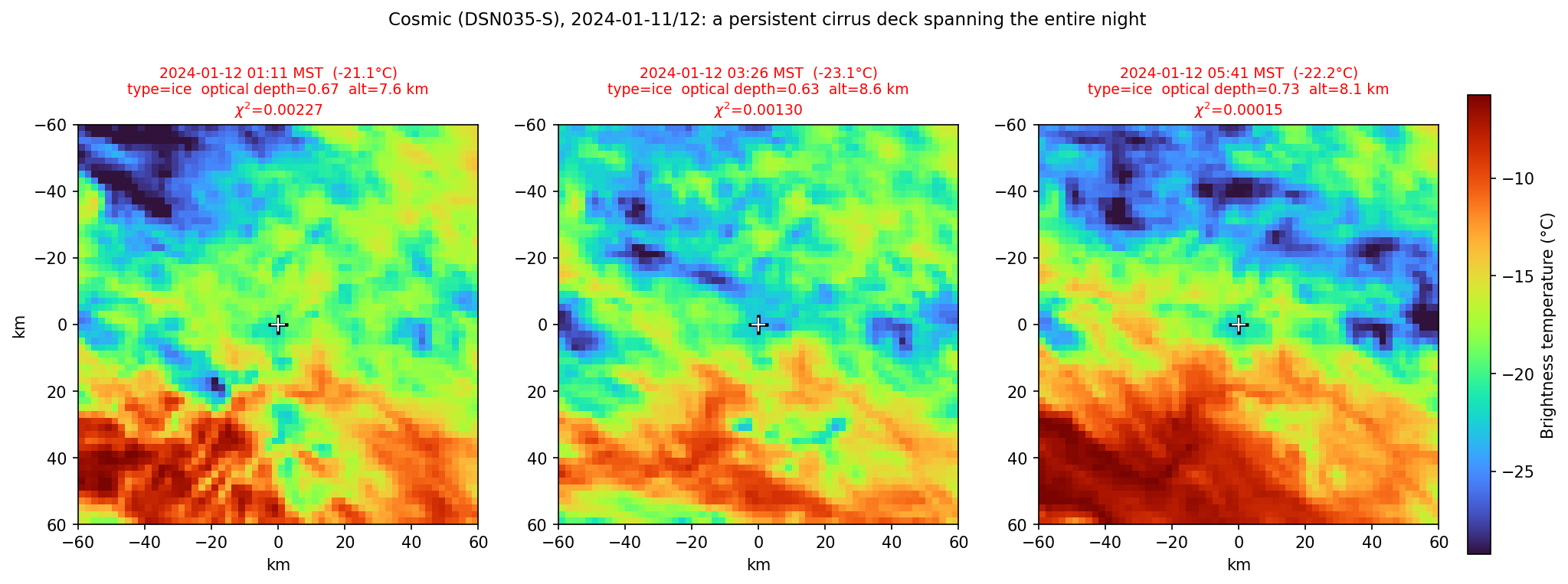}
\caption{GOES-18 IR (Channel 13) over Cosmic at three times spanning
  4.5 hours on 2024-01-11/12 MST, same color scale throughout. Cloud
  structure, phase, optical depth, and height are nearly unchanged
  across the whole interval: a single persistent cirrus deck, not
  discrete or moving cloud cells.}
\label{fig:M}
\end{figure}

Retrieving GOES-18 cloud-top phase, optical depth, and height for the
ACM-cloudy scans on 2024-01-11 shows why: every sampled case (15 of
15) is ice-phase cirrus, with a cloud-top height remarkably stable at
7--9~km for over four hours (Figure~\ref{fig:M}). This is not
scattered, moving cloud cells; it is a single, slowly-evolving cirrus
deck sitting at an almost unchanging altitude for most of the night.
That's essentially the mechanism's worst case realized in full: a
brightness trend so smooth and sustained that it is almost entirely
absorbed by $\chi^2$'s linear reference.

Tellingly, even on this night the underlying relationship between ACM
and $\chi^2$ survives, just compressed far below the operational
threshold: cloudy-flagged scans still show significantly higher
$\chi^2$ than clear-flagged ones (Mann--Whitney $p=6\times10^{-6}$; median
0.0015 vs.\ 0.00054, a 2.8$\times$ difference). The mechanism is not
broken on 2024-01-11, it operates exactly as the linear-reference
design predicts, just at an amplitude several times
too small for the threshold built around discrete, punctuated events to
register it.

\begin{figure}[htbp]
\centering
\includegraphics[width=\textwidth]{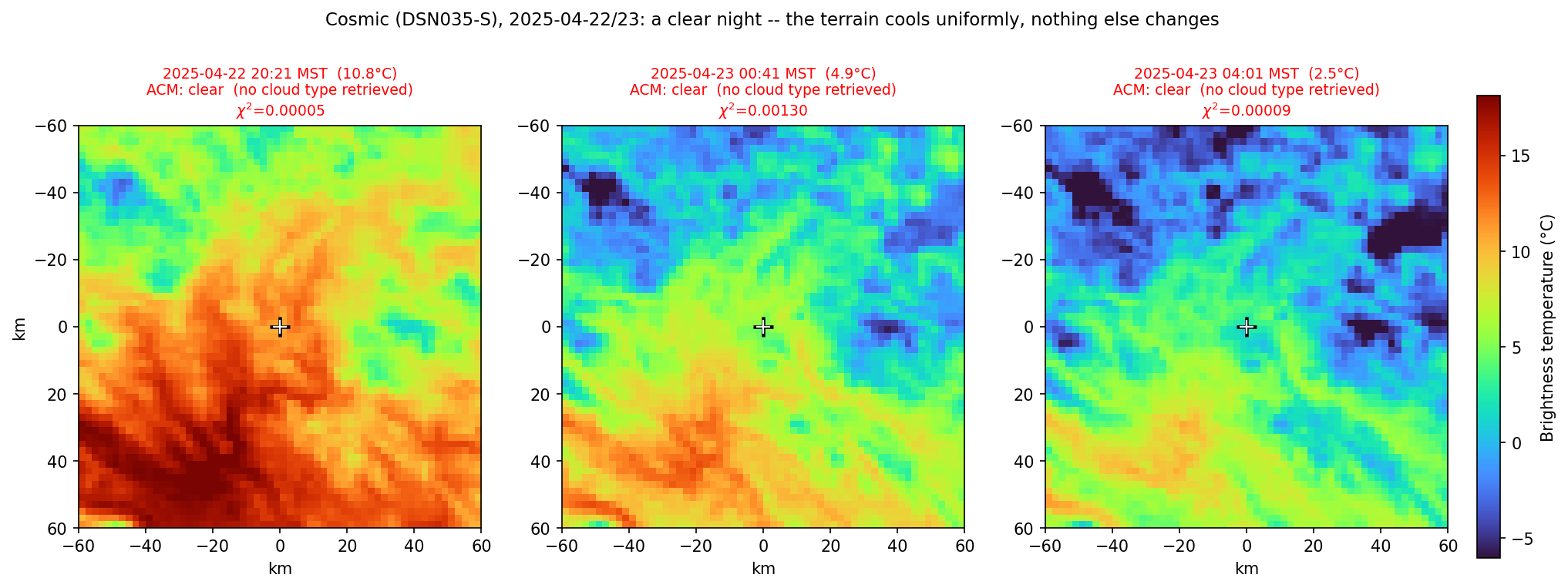}
\caption{GOES-18 IR (Channel 13) over Cosmic at three times on the
  clear night of 2025-04-22/23 MST; same color scale throughout. The
  terrain pattern is unchanged from frame to frame; only its overall
  temperature falls, as the ground cools radiatively.}
\label{fig:O}
\end{figure}

The third night, 2025-04-22, is the control that completes the picture.
All 93 readings are classified clear (83) or probably clear (10) by ACM;
$\chi^2$ never exceeds 0.0024 (median 0.00049), and the NSB itself
barely moves (21.41--21.77 mag arcsec$^{-2}$ all night). Sensitivity is
undefined, since no scan is classified cloudy, and specificity is
trivially 1.00: this is simply what a genuinely clear night looks like
in the statistic. The GOES-18 Channel~13 imagery says the same thing
(Figure~\ref{fig:O}). Sampled at eight times through the night, the site
pixel cools from 10.8$^\circ$C at 20:21 MST to 2.5$^\circ$C at 04:01,
the whole $120\times120$~km crop cools by essentially the same amount
(mean 9.9 to 1.7$^\circ$C), and the crop's spatial standard deviation
stays between 4.1 and 4.4$^\circ$C throughout. This is a fixed terrain
pattern sliding uniformly colder as the ground radiates, with no
evolving structure at all.

Set against 2024-01-11, this clear night shows what the persistent
cirrus does and does not do to $\chi^2$. Neither night approaches the
0.009 threshold, but the cirrus night's median $\chi^2$ (0.0013) is
2.6$\times$ the clear night's (0.00049) -- close to the 2.8$\times$
ratio found between cloudy- and clear-flagged scans within 2024-01-11
itself -- and 14\% of the cirrus night's readings exceed the clear
night's all-night maximum (0.0024). The information is present in
$\chi^2$ even where the operational threshold cannot use it, though
two nights cannot establish a usable alternative threshold, and the
pooled ROC analysis of Section~\ref{sec:valsites} indicates that a
lower threshold would not close the dark-site gap. At the operational
threshold, however, the second and third nights are indistinguishable
(both read clear throughout) although GOES-18 shows one of them
under cirrus for the entire night.  That is the practical content of
the blind spot.

The contrast among these nights is also a caution in its own right: a
single night's sensitivity/specificity pair is far too volatile to
serve as a standalone estimate of $\chi^2$'s real-world performance
(0.75/0.38 one night, 0.00/1.00 four nights later, at the same site and
instrument). This is why the comparison above pools several hundred matched readings per site rather than relying on any individual night.

\subsection{The Opposite Failure: ACM Clear, $\chi^2$ Cloudy} \label{sec:fp}

The reverse disagreement (ACM$<2$ but $\chi^2\ge0.009$) is rarer, 117
readings across the four SQM samples (33 at Catalina, 45 at Tubac, 28 at
Cosmic, 11 at Sugarloaf), and has a different character. For Tubac we
retrieved cloud properties for 20 of the 45 cases (Table~\ref{tab:tubac}): in 12 the ACM flag is clear, and in the other
8 it is ``probably clear'' with a liquid-phase cloud retrieved, at
1.5--3.8~km where a height was returned. Taken at face value, the
elevated $\chi^2$ in the first group comes from a non-atmospheric
source, while the second may be thin low cloud that ACM's infrared-only
nighttime tests handle poorly.

The false positives also cluster near local midnight. Pooling the four
SQM samples, 59\% of the 133 false-positive readings fall
within $\pm2$~hours of local midnight, versus 41\% of the
1{,}219 correctly-clear readings (odds ratio 2.1, Fisher exact
$p=9\times10^{-5}$), and the excess appears at each of the three sites
with enough false positives to test (Catalina, Tubac, and Cosmic, with
56--66\% near midnight); Sugarloaf has only 7.
Section~\ref{sec:establishing} shows why: the production $\chi^2$ is
systematically smaller near the beginning and end of each night than in
its middle, so threshold crossings, whether caused by cloud or not, are
concentrated in the middle of the night by construction. The midnight
excess among false positives is therefore expected from the pipeline
itself and does not by itself identify their cause; part of them is low
cloud that ACM misses.

\subsection{Simulated Cloud Events} \label{sec:mc}

To illustrate the expected response of $\chi^2$ to a genuine cloud
event under controlled conditions, we ran a Monte Carlo simulation of a
12-hour observing night divided into two 5-hour cloudless periods with
a 2-hour cloudy period between them. The method is detailed in
Appendix~\ref{app:mc}, which reproduces the production $\chi^2$
pipeline, including its quadratic edge regimes. We ran it for two
sites, both dark by NSB standards ($\sim$21--22 mag arcsec$^{-2}$) but
differing in proximity to a dominant regional light source: an
isolated site modeled on Sugarloaf ($\sim$21.9 mag arcsec$^{-2}$
baseline, $\sim$154~km from Tucson, its nearest major light source)
and a light-pollution-adjacent site modeled on Tubac ($\sim$21.3 mag
arcsec$^{-2}$ baseline, within reach of the Nogales/Rio Rico/Green
Valley light dome), for both SQM and TESS-W at their standard
cadences.

The simulation produces, for each site and instrument, the full time
series of NSB and $\chi^2$, along with the expected
clear-sky level E[$\chi^2_{\rm clear}$] computed as the median of
windows whose centers lie entirely within the photometric
period. These are displayed in Figure~\ref{fig:V}
(Appendix~\ref{app:mc}), with the NSB on top and the
windowed $\chi^2$ on a logarithmic scale below, with the detection
threshold and clear-sky expectation level as horizontal reference
lines.

From Figure~\ref{fig:V}, the behaviors of the SQM and TESS-W $\chi^2$ are
broadly similar in shape at both sites. The simulation uses a single,
shared atmospheric fluctuation signal for both instruments at each site
(the same real cloud event, observed by two instruments with different
cadence, window size, and noise characteristics) rather than
independently tuned per-instrument amplitudes, because SQM and TESS-W
observe the same physical sky. Under this construction the simulated
TESS-W/SQM $\chi^2$ ratio is $5$--$12\times$ under clear skies (TESS-W
larger) and $0.23$--$0.25\times$ under cloud (TESS-W smaller). The
cloudy-conditions ratio is structural and expected: TESS-W's smaller
window ($N=9$, versus SQM's $N=19$) sums fewer terms in the
un-normalized $\chi^2$ statistic, so for an identical shared signal
TESS-W's raw $\chi^2$ should run systematically lower than SQM's.
Co-located DSN014-S and DSN014-T readings at Tubac (423 pairs under SNC
over 16 nights, 10--30 November 2026) give a ratio of medians of 0.23
under clear skies (0.17--0.32, 68\% interval from a bootstrap over
nights) and 0.09 under cloud (0.07--0.13). The simulation therefore
overstates the clear-sky TESS-W $\chi^2$ by a factor of 20--50 and the
cloudy-sky TESS-W $\chi^2$ by a factor of about 2.5, although it
reproduces the sense of the cloudy-sky ratio. At the 0.009 threshold,
TESS-W flags none of the readings the SQM finds clear but only 40\% of
those the SQM flags as cloudy, so a TESS-W threshold should be lower
than the SQM one.

Because of the way $\chi^2$ is formulated, it starts rising above the
0.009 threshold roughly 25--40 minutes before the onset of cloud
conditions and drops below the threshold within about 35--45 minutes of
the onset of clear conditions, so cloudy conditions are detected over
roughly 3--4 hours rather than the 2 hours of actual cloud. The main
conclusion is that $\chi^2$ overstates the incidence of cloudy
conditions. The same finite-window smearing governs how widely any
brightness departure, cloud or otherwise, is spread in time
(Section~\ref{sec:window}).

\section{A Midnight Artifact of the $\chi^2$ Pipeline}
\label{sec:establishing}

Example nights in Paper~I (three each at Sugarloaf, DSN003-S, and
Tucson, DSN029-T) showed an unexpected common feature: $\chi^2$ rose
consistently in the middle of the night, regardless of whether the Moon
was above the horizon, and Section~\ref{sec:fp} found the same
time-of-night excess among false positives at four SQM sites. If the
pattern reflected the sky, it would imply that cloud, or another
condition capable of raising $\chi^2$, preferentially occurs near local
midnight. If instead it is a property of the statistic, uncorrected use
of $\chi^2$ would bias any cloud climatology or time-of-night analysis
built on it. This section shows that it is the latter, identifies the
cause, and isolates the genuine time-of-night signal that remains.

\subsection{The clustering} \label{sec:peaktime}

At every station in Section~\ref{sec:records}, the nightly maximum of the
production $\chi^2$ falls close to local midnight (Table~\ref{tab:shuffle}):
the median peak time is 23:55--00:32~MST, and 62--73\% of peaks fall
within $\pm2$~hours of midnight. The pattern holds at the darkest
remote site and at the brightest urban one, with SQM and TESS-W sensors,
and at both 5- and 10-minute cadence. Solar midnight at these longitudes
falls between 00:07 and 00:38~MST over the year, so clock and solar
midnight cannot be distinguished here. On its face, a pattern this
repeatable invites a physical explanation; the test below shows that
none is needed.

\subsection{A within-night shuffle test} \label{sec:shuffle}

A direct way to ask whether the clustering comes from the sky or from
the statistic is to destroy any real time-of-night structure while
keeping everything else fixed. For every night we randomly permuted the
NSB readings taken with the Sun below $-18^\circ$ among their own
timestamps, left the twilight readings in place, recomputed $\chi^2$
exactly as the pipeline does, and recorded the new peak time. The
shuffled night has the same length, cadence, number of readings, and
distribution of NSB values as the real one, and the same position
of every window within the night, but no information about \emph{when}
anything happened. If the clustering came from the sky, it would vanish
in the shuffled data. To recompute $\chi^2$ we reimplemented the pipeline
independently; the reimplementation reproduces the production values to
within $10^{-5}$~mag$^2$ for 95--100\% of readings at every station, and
the rest differ by about $2\times10^{-5}$, consistent with rounding of
the archived magnitudes.

\begin{deluxetable*}{llrrcccc}
\tablecaption{Clustering of nightly $\chi^2$ maxima near local midnight,
  real and shuffled. ``Production'' is the pipeline $\chi^2$; ``dark-only
  linear'' uses the interior (linear) window everywhere, computed from
  readings with the Sun below $-18^\circ$ only. Columns give the fraction
  of nightly maxima within $\pm2$~hours of local midnight; ``shuffled''
  permutes each night's astronomical-dark readings among their timestamps
  before recomputing $\chi^2$. Median peak times are for the production
  $\chi^2$.
  \label{tab:shuffle}}
\tablehead{\colhead{Station} & \colhead{Sensor, cadence} & \colhead{Nights} & \colhead{Median peak} & \multicolumn{2}{c}{Production} & \multicolumn{2}{c}{Dark-only linear} \\
\colhead{} & \colhead{} & \colhead{} & \colhead{(MST)} & \colhead{real} & \colhead{shuffled} & \colhead{real} & \colhead{shuffled}}
\startdata
Sugarloaf (DSN003-S) & SQM, 10 min & 3{,}402 & 00:10 & 0.73 & 0.77 & 0.49 & 0.54 \\
Cosmic (DSN035-S) & SQM, 5 min & 2{,}410 & 00:06 & 0.69 & 0.75 & 0.49 & 0.54 \\
Winer (DSN024-S) & SQM, 5 min & 315 & 00:32 & 0.62 & 0.71 & 0.42 & 0.51 \\
Santa Rita (DSN039-S) & SQM, 5 min & 183 & 00:10 & 0.70 & 0.79 & 0.56 & 0.58 \\
Tubac (DSN014-S) & SQM, 5 min & 557 & 00:05 & 0.69 & 0.77 & 0.50 & 0.52 \\
Catalina (DSN031-S) & SQM, 5 min & 1{,}126 & 23:55 & 0.64 & 0.74 & 0.46 & 0.50 \\
Tucson (DSN029-T) & TESS-W, 5 min & 1{,}752 & 00:13 & 0.67 & 0.79 & 0.50 & 0.54 \\
\enddata
\end{deluxetable*}

\begin{figure*}[htbp]
\centering
\includegraphics[width=\textwidth]{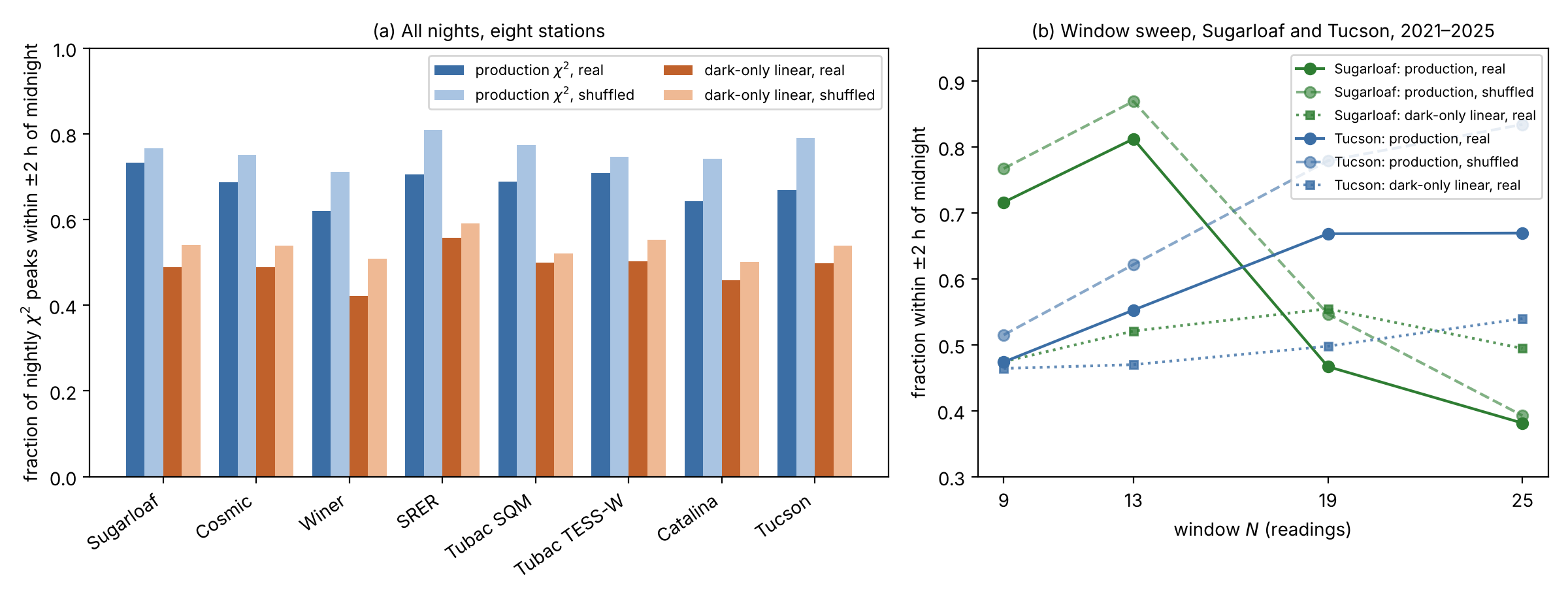}
\caption{(a) Fraction of nightly $\chi^2$ maxima within $\pm2$~hours of
  local midnight at eight stations, for the production $\chi^2$ and for a
  uniform linear window computed from astronomical-dark readings only,
  each on the real data and after shuffling each night's
  astronomical-dark readings. The real data never exceed their shuffled
  counterpart. (b) The same fraction against window size $N$ at
  Sugarloaf (10-minute cadence) and Tucson (5-minute), 2021--2025. The
  shuffled curve follows the fraction of the night covered by the
  quadratic edge zones; at Sugarloaf the edge zones cover the whole
  night for $N\ge19$, and the clustering collapses.}
\label{fig:null}
\end{figure*}

The result is unambiguous (Table~\ref{tab:shuffle};
Figure~\ref{fig:null}a). At every station the shuffled data cluster near
midnight \emph{at least} as strongly as the real data: 71--81\% of
shuffled peaks fall within $\pm2$~hours, against 62--73\% for the real
records. The same holds for the nights that the pipeline classifies as
clear (at Tucson, 82\% real against 85\% shuffled on the same 148 nights;
at Catalina, 80\% against 83\% on 238 nights; at Sugarloaf, 71\% against
75\% on 798 nights). A year of synthetic white noise at Sugarloaf's
cadence, with no signal of any kind, gives 75\% (72\% at 5-minute
cadence). The midnight clustering is therefore not a property of the
sky; it is what the pipeline produces from any input.

\subsection{Origin: the quadratic edge zones} \label{sec:mechanism}

The cause is the way the pipeline handles the beginning and end of each
night (Appendix~\ref{app:mc}). A pipeline ``night'' begins and ends with
the Sun at $-3^\circ$. In its first and last $2N+1$ readings, about
3.2~hours at either cadence, $\chi^2$ at each reading is computed from a
quadratic fit to only $h_n=\lfloor(N-1)/2\rfloor$ readings: 4 readings
at 10-minute cadence, leaving one degree of freedom, and 9 at 5-minute
cadence, leaving six. In the interior, $\chi^2$ comes from a linear fit
to $2h_n$ readings, leaving 6 or 16 degrees of freedom. Since $\chi^2$ is
an un-normalized sum of squared residuals, its expected value under the
same noise scales with the number of degrees of freedom, so edge-zone
values are about one-sixth (10-minute) or three-eighths (5-minute) of
interior values for an identical sky. The nightly maximum therefore
almost always falls in the interior. Because the edge zones extend about
1.6--1.9~hours into astronomical night at each end, the interior is the
middle of the night, from about 2.5~hours long in midsummer to 7~hours in
midwinter, centered on solar midnight. That geometry accounts for every
property of the clustering: its location at local midnight, its presence
at every site and in every season, its narrowing on short summer nights
and broadening on long winter ones, its independence from the Moon, and
its absence from independent satellite data: GOES-18 cloud cover at
Sugarloaf and Tucson, sampled hourly on 220 nights per site in
2023--2025, peaks in the early evening and shows no midnight maximum.

Removing the edge zones removes the clustering. With the interior linear
window applied uniformly and computed only from astronomical-dark
readings, 42--56\% of nightly maxima fall within $\pm2$~hours of
midnight, and the real data are at or slightly below their shuffled
counterpart (50--59\%) at every station (Table~\ref{tab:shuffle}). The
residual concentration toward the middle of the night in both is
geometric: a window centered on each reading cannot be placed in the
first and last half-window of the night, and the nights themselves are
centered on midnight.

\subsection{Window-duration dependence} \label{sec:window}

The same geometry explains how the clustering depends on the window size
$N$ (Figure~\ref{fig:null}b), since $N$ also sets the length of the edge
zones. At Tucson (5-minute cadence) the fraction within $\pm2$~hours
rises with $N$, from 0.47 at $N=9$ to 0.67 at $N=19$ and $N=25$, as the
edge zones lengthen and squeeze the interior toward midnight; the
shuffled data rise in step and stay above the real data (0.51 to 0.83).
At Sugarloaf (10-minute cadence) the fraction rises from 0.72 at $N=9$ to
0.81 at $N=13$, then collapses to 0.47 at $N=19$ and 0.38 at $N=25$: at
those sizes the edge zones (6.5 and 8.5~hours) cover the entire night,
there is no interior, and the quadratic fits run all night. The
dependence on window size, sharpest at an intermediate value at one site
and monotonic at the other, is a signature of the pipeline, not of a
characteristic timescale in the sky. The dark-only linear window shows no
comparable dependence (0.46--0.55 at both sites).

\subsection{A genuine signal: late-evening peaks at urban sites}
\label{sec:evening}

\begin{figure}[htbp]
\centering
\includegraphics[width=\textwidth]{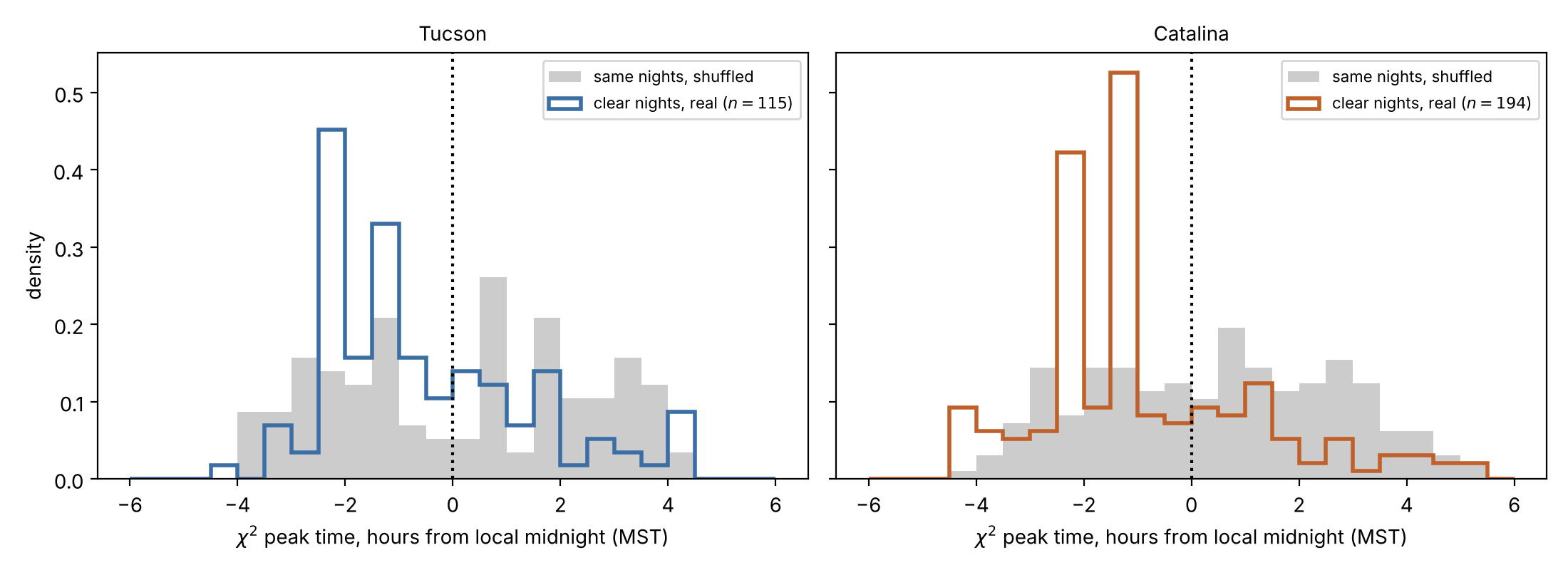}
\caption{Peak time of the dark-only linear $\chi^2$ on clear nights at
  Tucson and Catalina (outlines), compared with the same nights after
  shuffling (gray). On clear urban nights $\chi^2$ peaks most often at
  22:00--23:00~MST, about 1.5~hours before midnight.}
\label{fig:evening}
\end{figure}

With the edge effect removed, a real time-of-night signal appears, but
not at midnight. Figure~\ref{fig:evening} compares, for the clear nights
at the two urban sites, the peak times of the dark-only linear $\chi^2$
with those of the same nights after shuffling. At Tucson (115 clear
nights) the real median peak time is 22:56~MST against 00:34 shuffled,
and 55\% of peaks fall between 21:30 and 23:30 against 27\% shuffled
(two-sample Kolmogorov--Smirnov $p=7\times10^{-4}$). At Catalina (194
nights) the median is 22:40 against 00:37, with 56\% against 25\% in
the same interval ($p=1\times10^{-10}$). Trimming a further 90 minutes
from each end of astronomical night gives the same result
($p=2\times10^{-3}$ and $8\times10^{-10}$). The early peak is present in
every season at both sites (seasonal medians 22:20--23:00 at Tucson and
22:30--22:45 at Catalina), and shows no consistent day-of-week
dependence (weekend versus weekday medians 22:41 versus 23:07 at Tucson,
$p=0.05$; 22:37 versus 22:40 at Catalina, $p=0.66$). The dark sites show
no early shift: the clear-night medians are 00:20 at both Sugarloaf (645
nights) and Cosmic (156 nights).

A clear-night $\chi^2$ maximum marks the part of the night in which NSB 
departs most from a straight line over about 90 minutes. At
the urban sites that happens between about 22:00 and 23:00, which is
consistent with the decline of commercial and other evening lighting
documented in Paper~I, where the zenith NSB at Tucson falls
through the late evening before levelling off after midnight. At the
dark sites, where artificial light contributes little to the zenith
NSB, there is no comparable signal. Unlike the midnight
clustering, this feature survives the shuffle test, appears only where
artificial light dominates the sky, and is invisible in the production
$\chi^2$, whose edge zones suppress values before about 21:30 on many
nights.

\section{A Lunar Artifact at Moonrise and Moonset} \label{sec:lunarartifact}

Moonrise and moonset produce a smooth, non-cloud change in sky
brightness that departs from the local linearity assumed by $\chi^2$.
Before moonrise the NSB is nearly flat; as the Moon nears
and clears the horizon the sky brightens at an increasing and then
decreasing rate, and the reverse happens at moonset. A linear
reference cannot follow that S-shaped curve over a 90-minute
window. Paper~I's standard nightly conditions exclude the Moon above
$-10^\circ$, so the analyses of Section~\ref{sec:validation} are
unaffected, but a production pipeline that flags cloud on every night
is not.

\subsection{Data and Method} \label{sec:lunarmethod}

We used the 2026 records of two dark-site SQM-LE stations at 5-minute
cadence: Winer Observatory (DSN024-S; 2026 January 9 to November 1) and
the Santa Rita Experimental Range (DSN039-S; 2026 May 12 to November 1),
restricted to solar altitude below $-18^\circ$. One night at DSN039-S on
which the logger recorded two readings per 5 minutes was reduced to the
regular cadence. $\chi^2$ was computed per night exactly as in the
production pipeline ($N=19$). For every geometric moonrise and moonset
during astronomical night (topocentric, without refraction or a terrain
horizon) with at least 3~hours of data on each side, we recorded the
largest $\chi^2$ within $\pm1.25$~hours of the event. To isolate the lunar
effect from cloud, we kept only events with $\chi^2<0.009$ at every reading
from 1.25 to 3~hours before and after the event. Of 119 events, 29 meet
this criterion: 18 at Winer (11 moonrises, 7 moonsets) and 11 at the Santa
Rita Experimental Range (5 and 6). Their Moon illuminated fractions span
0.20--0.71; near full Moon, rising and setting fall outside astronomical
night.

\subsection{Results} \label{sec:lunarresults}

\begin{figure*}[htbp]
\centering
\includegraphics[width=\textwidth]{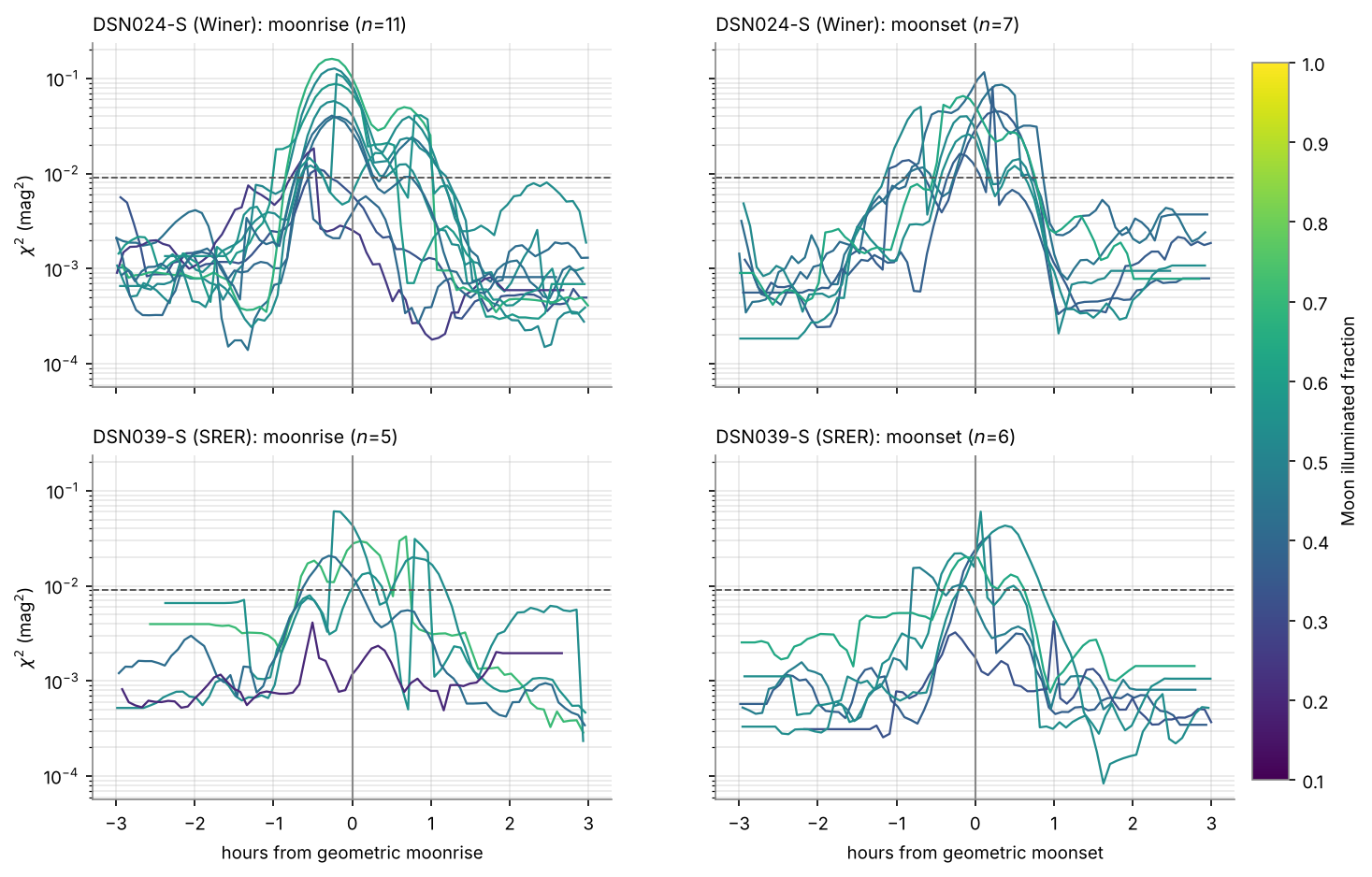}
\caption{$\chi^2$ around geometric moonrise (left) and moonset (right) on
  otherwise clear nights at Winer (DSN024-S, top) and the Santa Rita
  Experimental Range (DSN039-S, bottom), 2026, colored by the Moon's
  illuminated fraction. The dashed line marks $\chi^2=0.009$.}
\label{fig:W}
\end{figure*}

Figure~\ref{fig:W} shows the result. On otherwise clear nights $\chi^2$
rises from the clear-sky level of $\sim$0.001~mag$^2$ to a peak and returns
within about two hours, roughly the window duration. The median peak is
0.054~mag$^2$ at Winer and 0.031~mag$^2$ at the Santa Rita Experimental
Range, reaching 0.16~mag$^2$; 27 of the 29 events exceed 0.009 (all 18 at
Winer, 9 of 11 at the Santa Rita Experimental Range). The peak falls a
median of 14~minutes before geometric moonrise and 7~minutes after
geometric moonset, because the sky begins to brighten while the Moon is
still below the horizon.

\begin{figure*}[htbp]
\centering
\includegraphics[width=\textwidth]{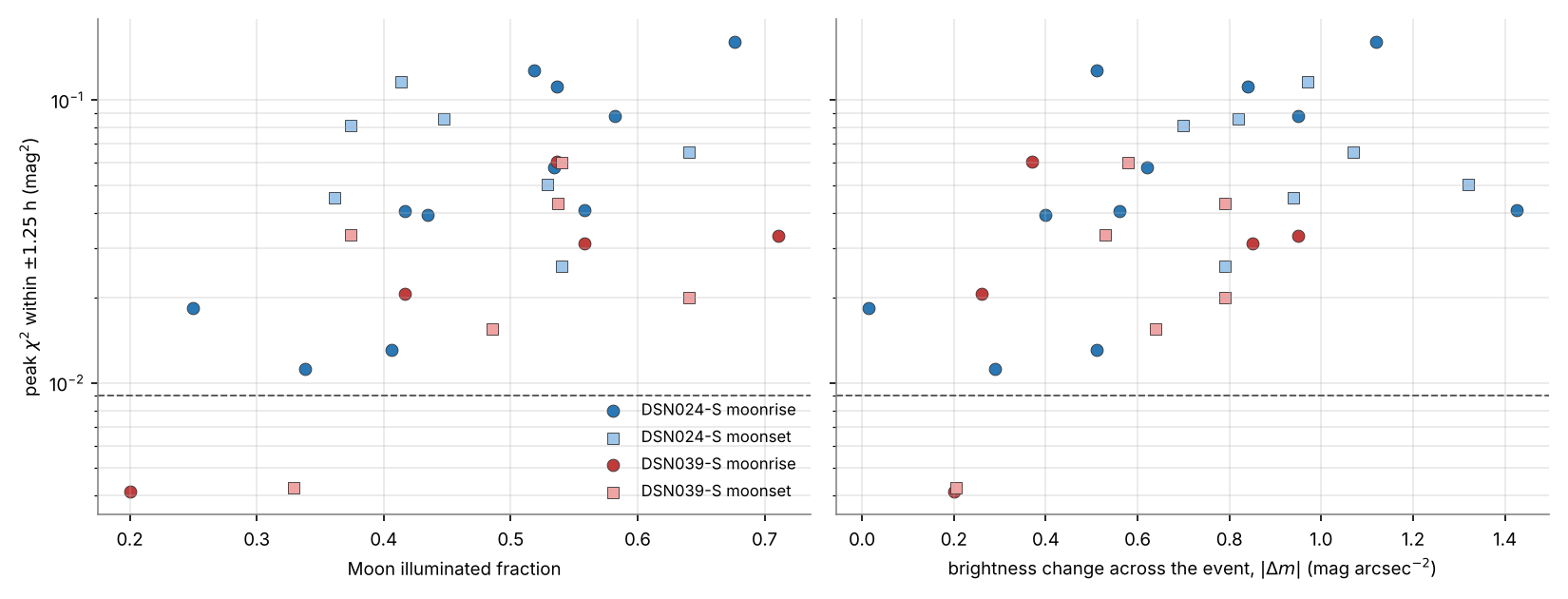}
\caption{Peak $\chi^2$ within $\pm1.25$~h of each clear-sky moonrise
  (circles) and moonset (squares) against the Moon's illuminated fraction
  (left) and the change in NSB across the event (right).}
\label{fig:X}
\end{figure*}

The size of the excursion follows how much the NSB changes
across the event (Figure~\ref{fig:X}; Spearman $\rho=0.56$, $p=0.002$)
more closely than lunar phase ($\rho=0.40$, $p=0.03$). The median change is
0.81~mag~arcsec$^{-2}$ at Winer and 0.58 at the Santa Rita Experimental
Range: the darker site brightens by more magnitudes under the same Moon,
and its excursions are correspondingly larger. The only two events that
stay below threshold are at the Santa Rita Experimental Range, with the
Moon 20\% and 33\% illuminated.

\subsection{A Remedy} \label{sec:lunarremedy}

\begin{figure*}[htbp]
\centering
\includegraphics[width=\textwidth]{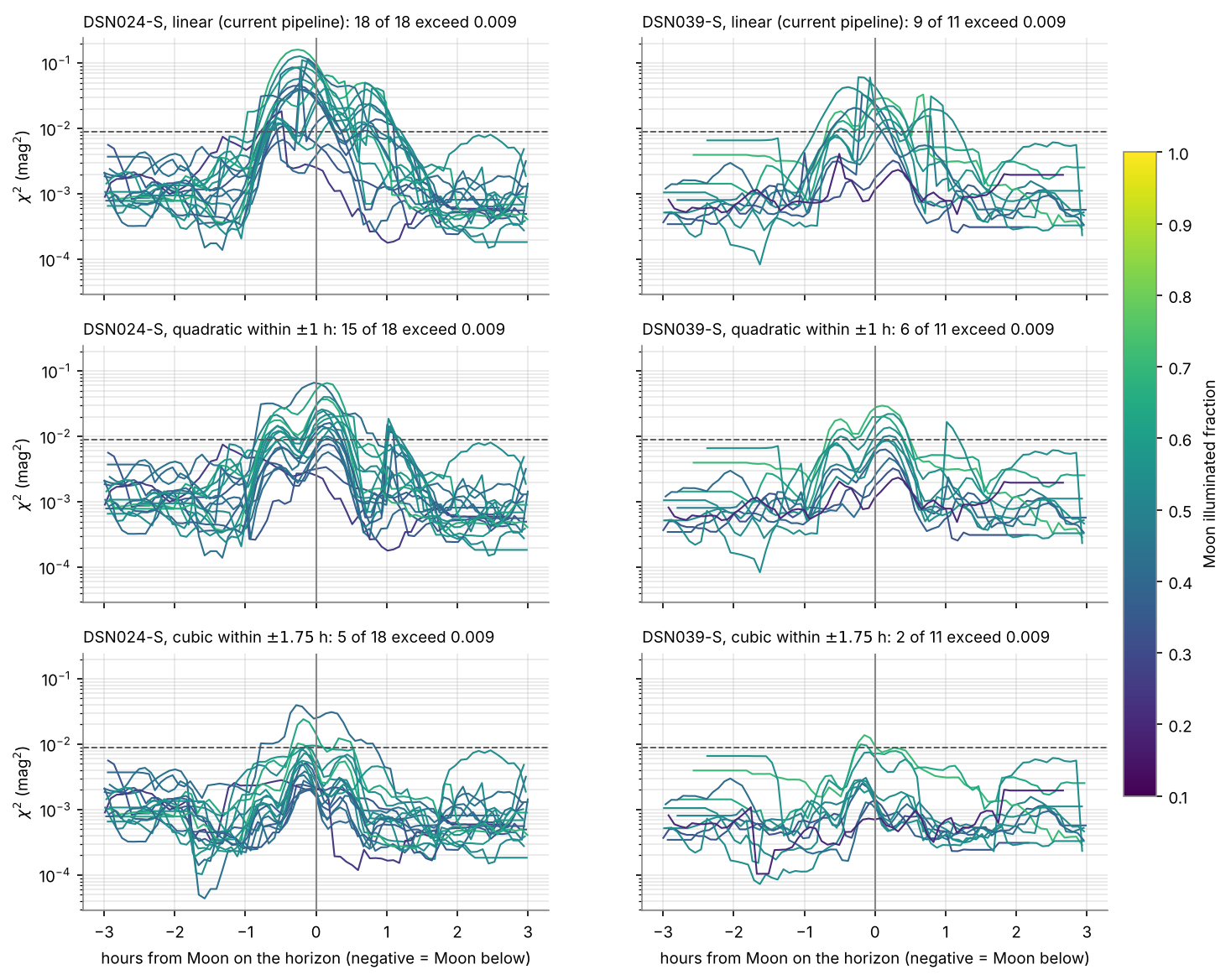}
\caption{As Figure~\ref{fig:W}, with moonsets reversed in time so that the
  Moon is below the horizon on the left in every panel, for the linear
  reference of the production pipeline (top), a quadratic within $\pm1$~h
  of each event (middle), and a cubic within $\pm1.75$~h (bottom).}
\label{fig:Y}
\end{figure*}

Because the lunar artifact is tied to predictable times, it can be handled
in the pipeline. We recomputed $\chi^2$ with a higher-order reference only
for readings near each geometric moonrise and moonset, keeping the linear
fit elsewhere (Figure~\ref{fig:Y}). A quadratic within $\pm1$~h leaves 21 of
the 29 clear events above threshold. A cubic, which can follow the S-shaped
brightening, applied within $\pm1.75$~h (one hour plus half a window, so
that no window containing the bend reverts to a linear fit) leaves 7 of 29
(5 at Winer, 2 at the Santa Rita Experimental Range), with median peaks of
0.0053 and 0.0031~mag$^2$. The residual exceedances are mostly at Winer with
the Moon 50--70\% illuminated, where the brightening begins well before
geometric moonrise; centering the correction on the observed onset of
brightening, or using each site's terrain horizon, may reduce them further.

The correction has a cost. A more flexible reference also absorbs part of
any slow cloud variation within the corrected interval: of the 87 events
that were not clear, the median $\chi^2$ within $\pm1.25$~h exceeds 0.009
for 80 with the linear reference and 67 with the cubic. Since the corrected
intervals cover about 3.5~hours around each moonrise and moonset, this
loss is confined to a small fraction of each lunar month, whereas the
uncorrected artifact flags clear sky as cloudy at nearly every clear
moonrise and moonset.

\section{Discussion} \label{sec:discussion}

\subsection{What $\chi^2$ Detects and What It Misses} \label{sec:discdetect}

At its established threshold, $\chi^2$ is a good detector of cloud that
changes NSB irregularly on timescales of tens of minutes: at
sites with substantial artificial skyglow it agrees with GOES-18 ACM for
86--88\% of readings. That is below the 94.6--97.2\% agreement reported by
\citet{cavazzani2020} at La Silla and Asiago, but the two studies differ
in algorithm, sites, satellite reference, and how readings were matched
to satellite data, so the figures are not directly comparable; the
present comparison, made reading by reading against 5-minute scans, also
counts disagreements of tens of minutes around cloud edges that the
Monte Carlo results of Section~\ref{sec:mc} show are intrinsic to any
windowed statistic. The sharper limitation is site darkness. At Cosmic
and Sugarloaf, 45--62\% of ACM-cloudy readings pass unflagged,
overwhelmingly thin, high cirrus (Section~\ref{sec:cirrus}), and a single
persistent cirrus deck can go unregistered for an entire night
(Section~\ref{sec:casestudy}); the ROC analysis shows that no threshold
choice recovers these readings without a substantial loss of
specificity. Where thin cirrus matters, a second measurement is needed. An
infrared sky-temperature channel, which \citet{massetti2023} found
complementary to NSB, is a natural candidate, since a cold, thin ice
layer is far more conspicuous in the thermal infrared than in visible
NSB; the GOES-18 comparison in Section~\ref{sec:cirrus} rests
on exactly that contrast.

We tested this directly at the two darkest sites. For each matched
reading at Cosmic and Sugarloaf we computed the GOES-18 split-window
brightness-temperature difference, BTD $=$ BT(10.3~$\mu$m) $-$
BT(12.3~$\mu$m) (Channels~13 and 15, $3\times3$-pixel mean), which is
large for thin ice cloud, and trained gradient-boosted classifiers
\citep{sklearn} on SQM time-series features ($\chi^2$, NSB relative to
the monthly clear-sky level, local variability and slope over 30 and
60~minutes, and time of night), with and without BTD, cross-validating
by night so that no night contributed to both training and
testing. The SQM features alone do not help consistently: against ACM
the AUC falls from 0.78 ($\chi^2$ alone) to 0.74 at Cosmic and rises
from 0.69 to 0.74 at Sugarloaf (readings fainter than 22.5 mag
arcsec$^{-2}$ excluded; $n=300$ and 448 readings with BTD). Adding BTD
raises the sensitivity at 92\% specificity from 0.54 ($\chi^2$ alone)
to 0.70 at Cosmic and from 0.38 to 0.89 at Sugarloaf. Much of this
gain is circular, because ACM's nighttime tests are themselves
infrared (BTD alone reaches AUC 0.93--0.94 and sensitivity
0.72--0.77). The SQM features add to BTD only at Sugarloaf, where they
raise the sensitivity at 92\% specificity from 0.77 to 0.89; at Cosmic
the combined model (0.70) does no better than BTD alone (0.72). Among
ACM-cloudy readings, the cloud $\chi^2$ flags is colder at Channel~13
than the cloud it misses (median $-12$ vs.\ $-6^\circ$C at Cosmic,
Mann--Whitney $p=0.02$; $-9$ vs.\ $-5^\circ$C at Sugarloaf, $p=0.07$),
while its BTD is not significantly different ($p=0.19$ and
0.08). Conversely, against a cirrus label defined independently of ACM
-- BTD exceeding the monthly clear-sky median by more than 0.5~K,
since clear-sky BTD itself varies from about $-0.3$~K in winter to
$+1.5$--2.3~K during the summer monsoon -- $\chi^2$ alone reaches an
AUC of 0.60--0.70 and the photometer-only models an AUC of only
0.62--0.72. The thin-cirrus information resides in the thermal
infrared, not in NSB; combining $\chi^2$ with a satellite
split-window flag, or with a ground-based infrared sky-temperature
channel, is the practical route to cirrus-aware cloud screening at
dark sites.

\subsection{Origin of the Midnight Artifact} \label{sec:discartifact}

The midnight clustering of $\chi^2$ maxima is a property of the
pipeline, not of the sky. The production statistic mixes two
estimators within each night: a quadratic fit to a short one-sided
window near the ends of the night and a linear fit to a longer centered
window in between. Because $\chi^2$ is an un-normalized sum of squared
residuals, the two have different expected values for the same sky, and
the larger interior values place the nightly maximum, and most threshold
crossings, in the middle of the night (Section~\ref{sec:mechanism}). The
shuffle test makes the point without any model: data with no
time-of-night information cluster as strongly as the real records. The
same mechanism explains the concentration of false positives near
midnight (Section~\ref{sec:fp}), and implies that the time-of-night
distribution of production cloud flags is shaped by the pipeline as well
as by the weather.

Once the edge regimes are removed, the time-of-night structure that
remains is physically sensible: a late-evening $\chi^2$ peak on clear
nights at urban sites, consistent with the decline of evening lighting,
and none at dark sites (Section~\ref{sec:evening}). That signal is small
on any given night, far below the cloud threshold, and is visible only
statistically over hundreds of clear nights.

\subsection{Implications for Cloud Screening} \label{sec:implications}

This has two practical implications for any NSB monitoring network
using a similar sliding-window residual statistic. First, the statistic
should be computed the same way throughout the night: with windows of the
same length and fit order, restricted to the part of the night that is
analyzed, or with the residual sum normalized by its degrees of freedom.
Mixing estimators with different expected values, as the DSN pipeline
does near the ends of each night, builds a time-of-night pattern into
the cloud flags. Second, an apparent temporal clustering in such a
statistic is not, by itself, evidence of a real atmospheric or
astronomical pattern, even when it is strong and repeatable across sites
and years. Shuffling each night's readings among their timestamps and
recomputing the statistic is a cheap and decisive test, because it
preserves everything about the data except their order; any pattern that
survives the shuffle comes from the method. We recommend applying it, and
cross-validating against an independent cloud-truth source such as a
satellite cloud mask, ASOS/METAR reports, an all-sky transmission monitor
\citep{aceituno2011}, or an all-sky camera \citep{mandat2014}, before
interpreting any diurnal, seasonal, or other systematic pattern in a
cloud statistic as a sky-condition effect.

The agreement analysis of Section~\ref{sec:validation} adds a second
implication, about what a $\chi^2$ flag does and does not mean. A
``cloudy'' flag at a dark site is reliable but incomplete: specificity
is 0.91--0.98 at Cosmic and Sugarloaf, so a flagged reading is rarely
clear sky, yet 45--62\% of ACM-cloudy readings pass unflagged,
overwhelmingly thin, high ice-phase cirrus (Section~\ref{sec:cirrus}),
and a night can sit under a persistent cirrus deck for hours without
$\chi^2$ ever approaching threshold (Section~\ref{sec:casestudy}). A
``clear'' flag therefore means only that no cloud-induced departure
from local linearity was detected, not that the sky was free of
cloud. Conversely, the readings flagged cloudy under clear sky
concentrate in the middle of the night, as the pipeline geometry
predicts (Sections~\ref{sec:fp} and \ref{sec:establishing}). For
analyses that depend on excluding thin cirrus, we recommend pairing
$\chi^2$ with an independent satellite cloud reference rather than
relying on $\chi^2$ alone, and, as the ROC analysis shows, not
expecting a lower threshold to close the dark-site gap.

The lunar artifact of Section~\ref{sec:lunarartifact} adds a third
implication. On moonlit nights, a cloud flag within about an hour of
moonrise or moonset is likely to be false at a dark site. Pipelines that
flag cloud on moonlit nights should either mask the readings within
$\pm1$--2~hours of each geometric moonrise and moonset or, as we tested,
fit a cubic rather than a line within $\pm1.75$~hours of each crossing;
both are inexpensive, because the times are known in advance.

\section{Conclusions} \label{sec:conclusions}

We have evaluated the sliding-window $\chi^2$ statistic as a cloud
detector for ground-based NSB photometers against GOES-18 cloud
classification at six site/instrument combinations. At its 0.009
threshold, SQM $\chi^2$ agrees well with GOES-18 at the brighter sites
(sensitivity 0.86--0.93) but misses 45\% and 62\% of satellite-cloudy
readings at Cosmic and Sugarloaf (sensitivity 0.22--0.38 at Sugarloaf,
depending on how condensation-affected faint readings are treated),
and a lower threshold does not close the gap.
The misses are overwhelmingly thin, high ice-phase cirrus (at
least 85\% of the cases examined at each of three sites), including a
night-long case of persistent cirrus in which $\chi^2$ never
approached threshold. At the night level, 15\% of the nights that
$\chi^2$ classifies as clear at Sugarloaf are cloudy in the satellite
mask, rising to 33\% in the summer monsoon. In simulations, $\chi^2$
flags a 2-hour cloud event over roughly 3--4 hours. Adding the GOES-18
split-window difference raises the sensitivity at 92\% specificity
from 0.38--0.54 ($\chi^2$ alone) to 0.70--0.89 at the two darkest
sites, whereas photometer-only models reach an AUC of at most 0.72
against independently defined cirrus.

We have also shown that the midnight clustering of nightly $\chi^2$
maxima, first seen in illustrative nights from Paper~I and echoed by the
concentration of false positives near midnight, is present at all eight
stations examined but is produced by the pipeline: near the beginning and
end of each night $\chi^2$ comes from quadratic fits to only 4--9
readings and is systematically small, so the nightly maximum falls in the
middle of the night. Shuffling each night's readings, or replacing them
with pure noise, leaves the clustering intact or strengthens it. With a
uniform linear window restricted to astronomical night the midnight excess
disappears, and a genuine signal appears instead: on clear nights at
Tucson and Catalina $\chi^2$ peaks at a median 22:56 and 22:40 MST, in
every season, consistent with the evening decline of artificial lighting.
Finally, moonrise and moonset raise $\chi^2$ above the threshold under
clear skies in 27 of 29 events at two dark sites, with median peaks of
0.03--0.05~mag$^2$, because the Moon's horizon crossing bends the NSB
curve away from local linearity. Fitting a cubic within
$\pm1.75$~hours of each crossing reduces this to 7 of 29, at the cost of
some sensitivity to cloud in those intervals.

Our experience with the DSN so far yields several recommendations
regarding cloud detection: \\
1) pair $\chi^2$ with an independent
satellite cloud reference, or with an infrared sky-temperature
measurement, where thin cirrus matters, particularly at dark
sites;\\
2) correct or mask $\chi^2$ around moonrise and moonset;\\
3) compute $\chi^2$ consistently, with windows of the same length and
fit order throughout the night;\\
4) test any diurnal, seasonal, or
other temporal pattern in such statistics against a within-night
shuffle and an independent cloud-truth source before
any interpretation.

\section{Acknowledgements} \label{sec:acknowledgements}

The DSN is operated by volunteers under the auspices of the SoAZ
Chapter of DarkSky International. We gratefully acknowledge support
for the DSN from a grant from PatternEnergy. 

We thank John Barentine for his collaboration in the pursuit of the DSN
project, as well as his insightful suggestions for this work. 

This manuscript was developed with extensive use of Claude
(Anthropic, claude.ai), an AI language model, for drafting, structural
editing, figure generation, reference management, and document
formatting. All scientific content, observational data, analysis, and
conclusions are the work of the author, who reviewed, corrected, and
takes full responsibility for all content.

\section*{Data Availability}

Figures and underlying data products were generated from the DSN
records of the stations in Table~\ref{tab:stations}, processed with
version~V04 of the DSN pipeline; the NOAA GOES-18 ABI-L2-ACM, -ACTP,
-COD, and -ACHA products and Channel~13 imagery (accessed via the
public NOAA Open Data Dissemination S3 archive) Data and analysis
code, including the shuffle-test script, are available from the
corresponding author upon request.

\software{astropy \citep{astropy}, numpy \citep{numpy}, pandas
  \citep{pandas}, matplotlib \citep{matplotlib}, scipy \citep{scipy},
  scikit-learn \citep{sklearn}}

\appendix

\section{Monte Carlo Simulation of the $\chi^2$ Statistic} \label{app:mc}

The NSB at each moment is modeled as the sum of a constant baseline
magnitude and a stochastic atmospheric fluctuation $\Delta m(t)$. The
fluctuation is generated by a stationary Gauss–Markov stochastic
two-component Ornstein--Uhlenbeck (OU; {uhlenbeck1930})
process representing cloud-induced sky brightening on two characteristic
timescales: a slow component with decorrelation time
$\tau_{\rm slow}=80$~min and a fast component with
$\tau_{\rm fast}=5$~min. At each discrete time step $dt$ the OU processes
are propagated as
\begin{equation}
x_i = x_{i-1}\,e^{-dt/\tau} + \sqrt{1-e^{-2dt/\tau}}\;\epsilon_i ,
\end{equation}
where $\epsilon_i$ is a standard normal deviate. The total fluctuation is
\begin{equation}
\Delta m = -\left(\left|a_{\rm slow}\,x_{\rm slow}\right| +
\left|a_{\rm fast}\,x_{\rm fast}\right|\right),
\end{equation}
where the sign of $\Delta m$ is site-dependent rather than universally
negative: brightening (negative $\Delta m$) at a light-pollution-adjacent
dark site, where cloud cover reflects nearby artificial light back down,
or darkening (positive $\Delta m$) at an isolated dark site, where cloud
cover instead blocks natural sky light (starlight, airglow) with
comparatively little artificial light nearby to reflect. The amplitude
parameters $a_{\rm slow}$ and $a_{\rm fast}$ are linearly ramped from
their photometric-night values ($a_{\rm slow}=0.001$~mag,
$a_{\rm fast}=0.005$~mag) to their cloudy-night values
($a_{\rm slow}=0.001$~mag, $a_{\rm fast}=0.634$~mag) over a 15-minute
transition window beginning at $t=300$~min (chosen to fall well after the
edge zone at the start of the night, so that all interior-region windows
before cloud onset are computed from an uncontaminated clear baseline);
the cloudy-night $a_{\rm fast}$ was chosen so that the peak
brightening/darkening excursion over the full 12-hour simulation is a
realistic $\sim$1.5~mag. The TESS-W instrument uses the same $a_{\rm fast}$
values as SQM at both timescales, rather than an independently tuned
amplitude: since SQM and TESS-W observe the same physical sky and the
same physical clouds, the simulation represents them with a single shared
atmospheric signal, letting any TESS-W/SQM $\chi^2$ difference emerge from
the instruments' different cadence, window size, and noise
characteristics rather than from an artificially different sky.

The sky is sampled at 0.5-minute intervals to produce a fine-grained
reference signal. Separate realizations are generated for SQM and TESS-W
to allow independent noise draws. For each simulated reading the true 
NSB within the instrument's cadence window is averaged over the
fine grid, and Gaussian photon noise is added. The SQM integration time
is computed from the Unihedron firmware formula
\begin{equation}
t_{\rm int} = \frac{1}{60}\,10^{\,0.3158\,({\rm mag}-12.63)}\ {\rm s},
\end{equation}
clipped to the hardware range [1, 70]~s. The per-reading noise is
\begin{equation}
\sigma = \frac{1.0857}{\rm SNR},\qquad
{\rm SNR} = {\rm SNR}_{\rm ref}\sqrt{\frac{f}{f_{\rm ref}}\,
\frac{t_{\rm int}}{t_{\rm ref}}},
\end{equation}
where $f=10^{-0.4\,{\rm mag}}$ is the relative flux and $f_{\rm ref}$
corresponds to 18 mag arcsec$^{-2}$. The SQM reference SNR
(${\rm SNR}_{\rm ref}=257$) was calibrated against real per-reading
$\chi^2$ data from Tubac (DSN014-S), restricted to astronomical night
(Sun below $-18^\circ$), to reproduce the observed clear-sky $\chi^2$
median of E[$\chi^2_{\rm clear}$]~$\approx7\times10^{-4}$. The TESS-W
reference SNR (${\rm SNR}_{\rm ref}=190$, applied with a fixed 60~s
integration rather than the adaptive SQM formula) was chosen so that
TESS-W's own clear-sky $\chi^2$ also lies comfortably below the 0.009
detection threshold; it was not tuned to reproduce a specific TESS-W/SQM
ratio, since the two instruments share a single atmospheric amplitude
rather than being independently fit. The SQM is sampled at 5-minute
cadence and the TESS-W at 10-minute cadence.

The $\chi^2$ statistic follows the definition used in the data-reduction
pipeline (Paper~I). For a window of $M$ consecutive readings $y_i$ with
time indices $x_i$ (centered on zero), a polynomial of degree $d$
($d=1$ or 2, depending on position in the night, see below) is fitted by
least squares and the residuals computed:
\begin{equation}
\chi^2 = \max\!\left(\sum_i \left(\hat y_i - y_i\right)^2,\ 10^{-5}\right),
\end{equation}
where $\hat y_i$ is the polynomial fit evaluated at $x_i$. The polynomial
detrending removes the smooth nightly arc of NSB before
measuring scatter, ensuring that $\chi^2$ responds to short-timescale
variability rather than systematic trends within the window. The floor of
$10^{-5}$~mag$^2$ prevents numerical issues on perfectly flat windows.

In the version of the pipeline used here (V04), windows of $N=19$
readings are used at 5-minute cadence and $N=9$ at 10-minute cadence;
faster records are thinned to 5~minutes, keeping a reading only if it
falls at least 4.5~minutes after the previous one kept. The half-width is
$h_n=\lfloor(N-1)/2\rfloor$ (9 for $N=19$, 4 for $N=9$). The pipeline
divides the record into nights, each a contiguous run of readings with
the Sun below $-3^\circ$, and uses three regimes within each night. For
each of the first $2N+1$ readings of the night, $\chi^2$ is computed from
a forward-looking window of $h_n$ readings beginning with the reading
itself, with a quadratic fit. For each of the last $2N+1$
readings, it is computed from a backward-looking window of the $h_n$
readings preceding the reading, again with a quadratic fit. In the
interior, $\chi^2$ at reading $i$ is computed from the $2h_n$ readings
$i-h_n$ through $i+h_n-1$, which include the reading itself, with a
linear fit; the interior window therefore spans 90~minutes at
5-minute cadence and 80~minutes at 10-minute cadence. The edge regimes
leave $h_n-3$ degrees of freedom (6 for $N=19$, 1 for $N=9$), against
$2h_n-2$ (16 and 6) in the interior; Section~\ref{sec:mechanism}
describes the consequence. The simulation of Section~\ref{sec:mc}
reproduces this scheme, and an independent implementation of it
reproduces the archived production $\chi^2$ to within $10^{-5}$~mag$^2$
for 95--100\% of readings at every station in Table~\ref{tab:stations}.

Under photon noise alone with per-reading standard deviation $\sigma$, the
expected clear-sky value is
\begin{equation}
{\rm E}[\chi^2_{\rm clear}] \approx (2h_n-2)\,\sigma^2_{\rm total},
\end{equation}
reflecting the two degrees of freedom (intercept and slope) consumed by
the degree-1 fit over the interior window's $2h_n$ points, where
$\sigma^2_{\rm total}$ includes both photon noise and the residual
atmospheric scatter that is not absorbed by the linear fit. In practice
the slowly varying OU component ($\tau=80$~min) is largely removed by the
fit within each window, and only the fast component ($\tau=5$~min)
contributes substantially to $\chi^2$ on clear nights.

The SQM noise calibration was fitted directly to calculated
per-reading $\chi^2$ data from Tubac (DSN014-S), restricted to
astronomical night: the SQM clear-sky $\chi^2$ median (readings on the
65 nights whose peak $\chi^2$ never exceeds the threshold) is
$5.1\times10^{-4}$~mag$^2$, with the overall median of all nighttime
readings ($8.9\times10^{-3}$~mag$^2$, or $2.6\times10^{-3}$~mag$^2$
with the Moon below $-10^\circ$) bracketing the adopted E[$\chi^2_{\rm
    clear}$]~$\approx7\times10^{-4}$ target.
The simulation gives TESS-W
the same physical sky signal as SQM, on the grounds that two
instruments observing the same clouds should not be assigned different
``true'' atmospheric amplitudes. Under this construction the simulated
ratio no longer matches the real one: it gives $5$--$12\times$ (clear)
and $0.23$--$0.25\times$ (cloudy) across the two simulated sites,
versus 0.23 and 0.09 measured with co-located DSN014-S and DSN014-T
readings at Tubac (10--30 November 2026; Section~\ref{sec:mc}).
That both measured ratios fall below unity is structural and
expected: the TESS-W window is smaller ($N=9$ versus $N=19$), and
because $\chi^2$ here is an un-normalized sum of squared residuals, a
smaller window sums fewer terms and should give a systematically
smaller $\chi^2$ for an identical underlying signal. The simulation
reproduces this only under cloud.
The clear-sky difference indicates that the adopted TESS-W reference
SNR overstates TESS-W clear-sky noise.
Figure~\ref{fig:V} shows one realization of the simulation for both sites
and both instruments; its results are discussed in Section~\ref{sec:mc}.

\setcounter{figure}{0}
\renewcommand{\thefigure}{A\arabic{figure}}
\begin{figure}[htbp]
\centering
\includegraphics[width=0.9\textwidth]{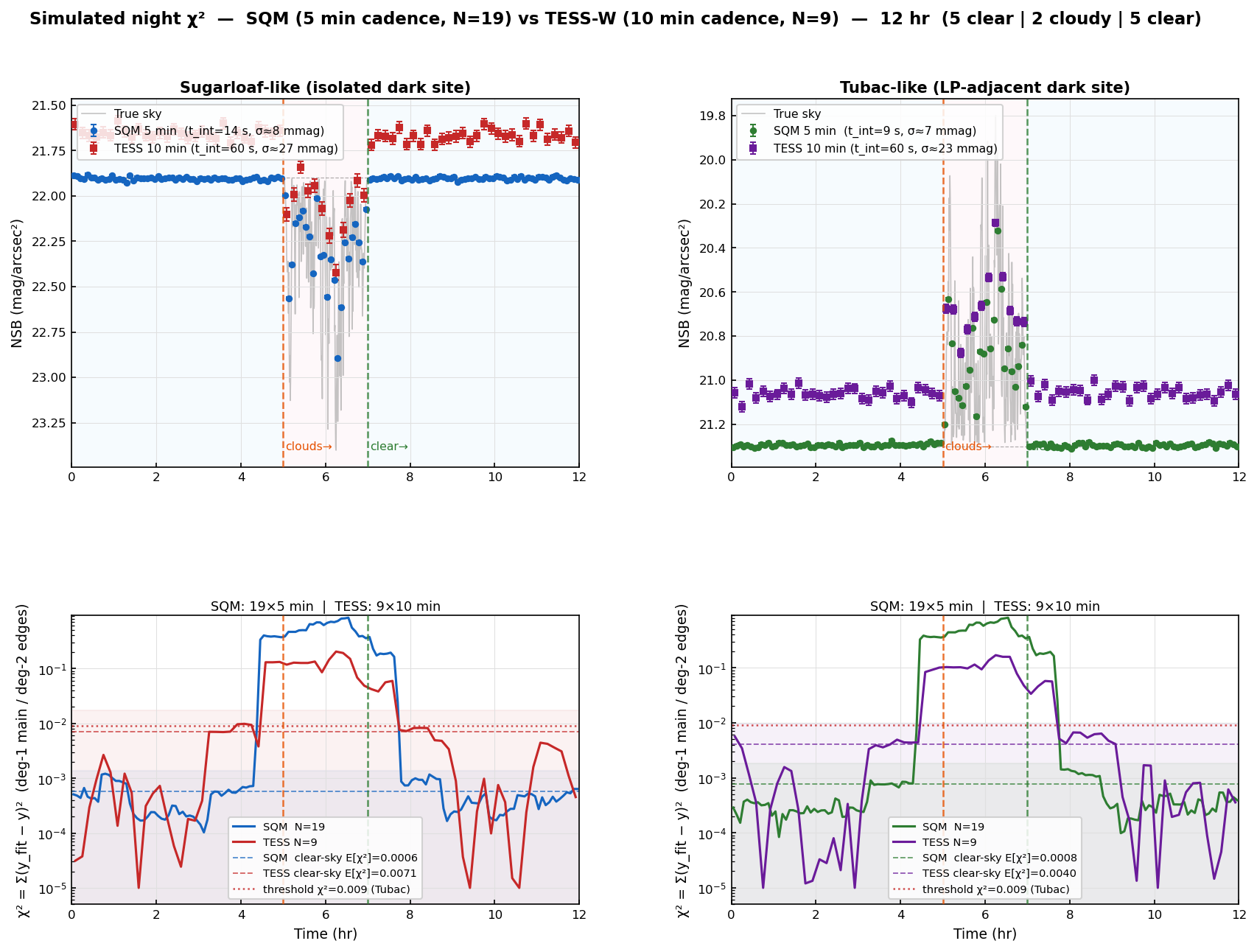}
\caption{Top: simulated NSB for an isolated dark site (Sugarloaf-like,
  left panels) and a light-pollution-adjacent dark site (Tubac-like,
  right panels) for SQM and TESS-W. Bottom: corresponding calculated
  $\chi^2$ for the NSB in the top panels. There are 144 and 72 readings
  per 12-hour simulation for SQM and TESS-W, respectively.}
\label{fig:V}
\end{figure}

\section{Tubac Disagreement Cases} \label{app:tubac}

Table~\ref{tab:tubac} lists the Tubac readings in which SQM $\chi^2$ and the
GOES-18 ACM classification disagree, with the co-located GOES-18 cloud
retrievals, as summarized in Sections~\ref{sec:cirrus} and \ref{sec:fp}.

\setcounter{table}{0}
\renewcommand{\thetable}{B\arabic{table}}
\begin{deluxetable}{llrcccc}
\tabletypesize{\scriptsize}
\tablecaption{GOES-18 cloud phase, optical depth (COD), and cloud-top height for Tubac (DSN014) scans where SQM $\chi^2$ and GOES-18 ACM classification disagree, drawn from the $n=472$ Tubac sample of Section~\ref{sec:valsites}. ``ACM cloudy / SQM clear'' ($n=23$): SQM $\chi^2<0.009$ but ACM$\ge2$ (all such cases in the sample). ``ACM clear / SQM cloudy'' ($n=20$ of 45 available): SQM $\chi^2\ge0.009$ but ACM$<2$. COD and height are blank (--) where the satellite retrieval was not attempted, typically because ACM found no cloud. \label{tab:tubac}}
\tablehead{\colhead{Scan time (UTC)} & \colhead{Group} & \colhead{SQM $\chi^2$} & \colhead{ACM flag} & \colhead{Cloud phase} & \colhead{COD} & \colhead{Height (km)}}
\startdata
2025-07-17 04:21 & ACM clear / SQM cloudy & 0.02211 & 0 & clear & -- & 1.8 \\
2025-07-30 06:06 & ACM clear / SQM cloudy & 0.98203 & 0 & clear & -- & -- \\
2025-08-22 03:36 & ACM clear / SQM cloudy & 0.01436 & 0 & clear & -- & -- \\
2025-08-22 04:01 & ACM clear / SQM cloudy & 0.04209 & 0 & clear & -- & -- \\
2025-08-24 04:46 & ACM clear / SQM cloudy & 0.01297 & 0 & clear & -- & 5.4 \\
2025-08-25 07:16 & ACM clear / SQM cloudy & 0.00983 & 0 & clear & -- & -- \\
2025-08-25 07:26 & ACM clear / SQM cloudy & 0.00935 & 0 & clear & -- & -- \\
2025-10-14 03:26 & ACM clear / SQM cloudy & 0.05394 & 0 & clear & -- & -- \\
2025-10-16 06:31 & ACM clear / SQM cloudy & 0.01104 & 0 & clear & -- & -- \\
2025-11-16 04:31 & ACM clear / SQM cloudy & 0.45935 & 1 & liquid & -- & 3.5 \\
2025-11-20 09:41 & ACM clear / SQM cloudy & 0.08567 & 1 & liquid & -- & 1.5 \\
2025-11-20 09:51 & ACM clear / SQM cloudy & 0.06426 & 1 & liquid & -- & -- \\
2025-11-23 11:46 & ACM clear / SQM cloudy & 0.07168 & 1 & liquid & -- & 3.8 \\
2025-11-24 07:21 & ACM clear / SQM cloudy & 0.01304 & 1 & liquid & -- & -- \\
2025-12-13 05:56 & ACM clear / SQM cloudy & 0.01140 & 0 & clear & -- & -- \\
2025-12-19 09:26 & ACM clear / SQM cloudy & 0.00923 & 0 & clear & -- & -- \\
2025-12-21 05:21 & ACM clear / SQM cloudy & 0.01965 & 1 & liquid & -- & -- \\
2026-03-11 06:36 & ACM clear / SQM cloudy & 0.01042 & 0 & clear & -- & -- \\
2026-04-14 07:41 & ACM clear / SQM cloudy & 0.02568 & 1 & liquid & -- & 3.0 \\
2026-04-14 08:56 & ACM clear / SQM cloudy & 0.04425 & 1 & liquid & -- & -- \\
2025-07-23 09:21 & ACM cloudy / SQM clear & 0.00012 & 2 & ice & 0.52 & 4.2 \\
2025-08-04 09:36 & ACM cloudy / SQM clear & 0.00005 & 3 & ice & 0.34 & 9.5 \\
2025-08-04 10:01 & ACM cloudy / SQM clear & 0.00108 & 2 & ice & 0.48 & 4.2 \\
2025-08-04 11:11 & ACM cloudy / SQM clear & 0.00161 & 3 & ice & 0.45 & 11.7 \\
2025-08-15 04:16 & ACM cloudy / SQM clear & 0.00285 & 3 & ice & 6.24 & 11.7 \\
2025-08-21 04:16 & ACM cloudy / SQM clear & 0.00015 & 3 & ice & 1.78 & 12.9 \\
2025-08-26 04:31 & ACM cloudy / SQM clear & 0.00545 & 3 & ice & 0.67 & 8.3 \\
2025-11-18 10:41 & ACM cloudy / SQM clear & 0.00425 & 3 & ice & 2.59 & 10.4 \\
2025-11-20 11:56 & ACM cloudy / SQM clear & 0.00557 & 2 & mixed & 16.00 & 3.5 \\
2025-12-24 11:26 & ACM cloudy / SQM clear & 0.00392 & 3 & ice & 3.76 & 9.8 \\
2025-12-30 11:16 & ACM cloudy / SQM clear & 0.00150 & 3 & ice & 0.47 & 13.6 \\
2026-02-13 03:06 & ACM cloudy / SQM clear & 0.00211 & 3 & ice & 3.74 & 9.6 \\
2026-03-10 04:01 & ACM cloudy / SQM clear & 0.00666 & 3 & ice & 5.30 & 7.8 \\
2026-03-16 04:56 & ACM cloudy / SQM clear & 0.00062 & 3 & ice & 0.18 & 4.2 \\
2026-03-16 07:01 & ACM cloudy / SQM clear & 0.00193 & 3 & ice & 0.33 & -- \\
2026-03-16 07:16 & ACM cloudy / SQM clear & 0.00670 & 3 & ice & 0.31 & -- \\
2026-03-16 07:51 & ACM cloudy / SQM clear & 0.00652 & 3 & ice & 0.28 & -- \\
2026-04-19 10:36 & ACM cloudy / SQM clear & 0.00252 & 3 & ice & 0.31 & 9.9 \\
2026-04-21 11:01 & ACM cloudy / SQM clear & 0.00454 & 3 & ice & 0.27 & 2.4 \\
2026-07-08 05:01 & ACM cloudy / SQM clear & 0.00636 & 3 & ice & 3.13 & 8.9 \\
2026-07-10 05:01 & ACM cloudy / SQM clear & 0.00700 & 3 & ice & 9.73 & 11.3 \\
2026-07-10 05:51 & ACM cloudy / SQM clear & 0.00736 & 3 & ice & 5.72 & 10.6 \\
2026-07-11 05:11 & ACM cloudy / SQM clear & 0.00161 & 3 & ice & 2.99 & 10.2 \\
\enddata
\end{deluxetable}

\clearpage
\let\rtxSaveTwoColGrid\twocolumngrid
\renewcommand{\twocolumngrid}{\onecolumngrid}

\let\twocolumngrid\rtxSaveTwoColGrid

\end{document}